\documentclass[prd,onecolumn,nofootinbib]{revtex4-2}
\pdfoutput=1
\usepackage{graphicx}
\usepackage{amsmath,amssymb}
\usepackage{braket} 
\usepackage{booktabs}
\usepackage{xcolor}
\usepackage[colorlinks=true,linkcolor=blue!50!black,citecolor=blue!50!black,urlcolor=blue!50!black]{hyperref}
\usepackage{orcidlink}

\newcommand{\f}{\mathfrak{f}}
\newcommand{\bk}{\mathfrak{b}}
\newcommand{\shat}{\hat s} 
\def\eq#1{Eq.~(\ref{#1})}

\begin{document}

\title{\texorpdfstring{{\color[rgb]{0.6,0,0}A study of entanglement among particle momenta\\[1pt]{\normalsize II, $Z$ bosons, top quarks and jets at the LHC}}}{A study of entanglement among particle momenta II: Z bosons, top quarks  and jets at the LHC}} 
 
\author{\bf M. Fabbrichesi$^{a\, \orcidlink{0000-0003-1937-3854}}$}
\author{\bf   R. Floreanini$^{a}\, \orcidlink{0000-0002-0424-2707}$}
\author{\bf L. Marzola$^{{b,c\, \orcidlink{0000-0003-2045-1100}}}$}
\affiliation{$^{a}$INFN, Sezione di Trieste, Via Valerio 2, I-34127 Trieste, Italy}
\affiliation{$^{b}$Laboratory of High-Energy and Computational Physics, NICPB, R\"avala pst 10, 10143 Tallinn, Estonia}
\affiliation{$^{c}$Institute of Computer Science, University of Tartu, Narva  mnt 18, 51009 Tartu, Estonia}

\date{\today}

\begin{abstract}
The momenta of the particles produced in a collision are quantum variables, and the $S$ matrix predicts that they are entangled.
We study this entanglement at the LHC by means of hemispherical projections, which discretize the momentum state of each particle pair into a two-qubit state that we compute at leading order. The decay $H\to ZZ^*$ gives a Bell
state for any choice of hemispheres. In top-quark pair production, with hemispheres transverse to the beam, gluon
fusion gives a Bell state and quark--antiquark annihilation a mixture of two Bell states, so that the state of
the pair is strongly entangled and its entanglement grows with the invariant mass. For final states with jets ($b\bar b$,
$\gamma+$jet, and a quark jet with a gluon jet) the state is a Bell state for any acceptance. Extending our analysis to the spins, we find that momenta and spins become entangled only in the $q\bar q\to t\bar t$ process, and that, with the spins quantized along the beam, parity and angular momentum fix the momentum
state. All the results depend on how the spin states at different momenta are identified, most strongly for massless partons.
\end{abstract}
 
\maketitle

\section{Introduction}
\label{sec:intro}

Two quantum systems are entangled when their joint state cannot be written as a product of states of each system, or as a statistical mixture of such products.
The entanglement between the spins of the particles produced at colliders is by now the subject of an extensive literature, a  partial list of which can be found in~\cite{Barr:2024djo,Afik:2025ejh}. It has been observed in the decays of $B$ mesons~\cite{Fabbrichesi:2023idl}, top-quark pair production~\cite{ATLAS:2023fsd,CMS:2024pts} and in the decays of the charmonium system~\cite{Fabbrichesi:2024rec}. In all these analyses the spin density matrix is determined through the angular distributions of the decay products, at each
value of the momenta. The latter are then simply treated as classical variables that characterize the observed event distribution.

The momenta, however, are quantum variables themselves. A particle pair produced in a collision or in a decay is in a coherent superposition
of bipartite momentum eigenstates, constrained by momentum conservation, and this superposition can be entangled. In particular, in the
center-of-mass (CM) frame of a two-body final state, the two momenta are opposite, $\vec p$ and $-\vec p$, and the produced state is a superposition over the direction of $\vec p$, with coefficients given by the scattering amplitudes.
The momenta of the two particles are therefore correlated as in the state considered by Einstein, Podolsky and Rosen~\cite{Einstein:1935rr}.

Since the momenta are continuous variables, the density matrix that describes the momentum state of the system is infinite dimensional, and the tools developed for qubits, the two-level quantum systems for which the measures of entanglement are best understood, do not apply to it
directly. Coarse graining solves the problem: the momentum of each particle is assigned to one of two opposite hemispheres, forward
($\f$) or backward ($\bk$) with respect to a chosen axis $\hat n$, and the two-particle momentum state is mapped onto a two-qubit
state. Since the two momenta are opposite, only two configurations of the pair are possible: particle 1 in $\f$ and
particle 2 in $\bk$, which we denote by $\ket{\f;\bk}$, or the reverse, $\ket{\bk;\f}$. The coarse-grained state describes how the
pair is distributed between these two configurations and, through its off-diagonal elements, the quantum coherence between them.
When the coherence is maximal the state is one of the two Bell states
\begin{equation}
\ket{\Psi^\pm}=\frac{1}{\sqrt2}\big(\ket{\f;\bk}\pm\ket{\bk;\f}\big),
\label{eq:bell}
\end{equation}
which are maximally entangled. Conversely, when the coherence vanishes, the state is a classical mixture of the two configurations with no
entanglement. For a two-qubit system, entanglement can be quantified with the concurrence, $0\leq\mathcal C\leq 1$, which is null for separable states and equals one for the Bell states. Similarly, Bell nonlocality can be quantified with the Horodecki parameter $0\leq\mathfrak m_{12}\leq 2$, which exceeds one when the state can violate the Bell inequality of Clauser, Horne, Shimony and Holt (CHSH) in a dedicated Bell test. In a previous paper~\cite{Fabbrichesi:2026jvm}, which we refer to as paper~I, we demonstrated this procedure for the $e^+e^-\to\tau^+\tau^-$ process.  A discretization of continuous variables in the computation of quantum observables has been previously proposed in Refs.~\cite{Bell_Aspect_2004,Cetto1985}. Recently a discretization of the momenta has also been implemented  in the decays of the Higgs boson into gauge bosons at the LHC~\cite{Aguilar-Saavedra:2025njw}.

In this paper we apply the hemisphere construction of paper~I to three processes observed at the LHC, and we compute the coarse-grained states at leading order, that is, with the tree-level amplitudes of the Standard Model. The first process we consider is the decay $H\to ZZ^*$ of the Higgs boson, in which one of the two $Z$ bosons is off-shell. Because the Higgs boson is a scalar, the CM result does not depend on the details of its production process. The second example we treat is top-quark pair production, $pp\to t\bar t$. The partonic channels $q\bar q\to t\bar t$ and $gg\to t\bar t$ give different coarse-grained states, which the parton luminosities then combine. We give all the partonic results in closed form and evaluate the hadronic state with
the PDF4LHC21 luminosities~\cite{PDF4LHCWorkingGroup:2022cjn}. The last process we analyze is the production, again at leading order, of final states
with jets such as $b\bar b$, $\gamma+$jet, and a quark jet with a gluon jet.  Considering massless partons, we impose a cut on the scattering angle, mimicking the experimental acceptance, to regulate the forward peaks of the amplitudes involving a gluon exchange, and the state follows from an azimuthal selection rule on the involved helicity amplitudes.  Their dependence on the azimuthal angle $\phi$ around the beam axis, taken along $z$, is a phase $e^{i\nu\phi}$ with the integer $\nu$ fixed by the helicities. This integer determines which Bell state, if any, each amplitude contributes. The first two processes span the range of possible outcomes. For hemispheres taken along the $y$ axis, $H\to ZZ^*$ gives exactly $\ket{\Psi^+}$, $gg\to t\bar t$ gives exactly $\ket{\Psi^-}$, and
$q\bar q\to t\bar t$ gives a mixture of the two states, and entanglement depends on the invariant mass of the produced pair. For jets the same structure gives $\ket{\Psi^-}$ in all channels. 

These outcomes reflect the azimuthal structure of the amplitudes, which depends on how spin is treated. In fact, the $S$-matrix formalism gives the joint momentum--spin state of the produced particles, and the momentum state is then obtained by tracing over the spins. This operation requires the identification of spin states at different
momenta: with the helicity formalism, the spin is quantized along the momentum of each particle, hence the helicity states at different momenta correspond to different spin states. Furthermore, the transverse axes depend on the prescription utilized for the rotation that defines the same helicity states. In the canonical formalism, instead, the quantization refers to a fixed axis that does not depend on any momentum. The two choices give the same cross sections and spin correlations, but different coarse-grained states. For massive particles we compare the two, while for massless partons only the helicity formalism can be employed.

Momentum entanglement in particle collisions has been discussed in various works~\cite{Seki:2014cgq,Peschanski:2016hgk,Peschanski:2019yah,Faleiro:2016lsf,Kowalska:2024kbs,Low:2024hvn,Sou:2025tyf,Peschanski:2026edo}, mostly in the context of entanglement between the forward and scattered particles. In our case, we only consider entanglement among the particles produced in the collision.

The paper is organized as follows. Section~\ref{sec:method} defines the coarse-grained momentum states, states what the
construction measures and sets up the conventions.
Sections~\ref{sec:hzz} and \ref{sec:ttbar} give the momentum states of $H\to ZZ^*$ and of $pp\to t\bar t$. For the latter we
also give the state defined by the pseudo-spin operators of paper~I, a second discretization
that uses the hemisphere projectors and the inversion of the momentum instead of the hemisphere states, and keeps the whole state.
In Sec.~\ref{sec:joint} we keep the spins and compute the joint state of momenta and spins, in
which each particle carries a hemisphere qubit and a spin, first for $H\to ZZ^*$ and the partonic channels of $t\bar t$ production,
and then for $pp\to t\bar t$. Section~\ref{sec:jets} deals with the final states with jets, Section~\ref{sec:measurable} identifies the part of these states that can be reconstructed from data, and
Section~\ref{sec:summary} summarizes and discusses the results.

\section{Coarse-grained momentum states}
\label{sec:method}

We start by defining the coarse-grained state of a particle pair and the quantities that characterize it, by stating what the construction
measures and by setting up the conventions.

\subsection{Definition}

For a two-body final state in its CM frame, the state prepared from a given initial state is
\begin{equation}
\ket{\Psi}\propto\sum_{k}\int d\Omega\;\mathcal M^{(k)}(\Omega)\,\ket{\vec p,-\vec p}\otimes\ket{k},
\end{equation}
where $\ket{\vec p,-\vec p}$ is the state in which particle 1 has momentum $\vec p$ and particle 2 has momentum $-\vec p$,
$\Omega=(\theta,\phi)$ is the direction of $\vec p$, whose magnitude is fixed by the kinematics, and $\mathcal M^{(k)}(\Omega)$ is
the amplitude for the final state production with the helicities and colors collected in the label $k$. The state of the momenta alone
follows from the trace over $k$ and from the incoherent average over the helicities and colors of the initial state:
\begin{equation}
\rho_p\propto\sum_k\int d\Omega\,d\Omega'\;\mathcal M^{(k)}(\Omega)\,\mathcal M^{(k)*}(\Omega')\,
\ket{\vec p,-\vec p}\!\bra{\vec p\,',-\vec p\,'} .
\label{eq:rho_p}
\end{equation}
This density matrix is infinite dimensional. We reduce it to that describing two qubits by coarse graining, as in paper~I. Given an axis $\hat n$, the forward hemisphere $h=\f$ contains the directions with
$\hat p\cdot\hat n>0$ and the backward hemisphere $h=\bk$ those with $\hat p\cdot\hat n<0$. To each hemisphere we associate the
hemisphere state $\ket h$ of one particle, $h\in\{\f,\bk\}$, the uniform superposition of the momentum eigenstates with direction in $h$, at the magnitude of the momentum fixed by the kinematics. With the Lorentz-invariant normalization $\braket{\vec p\,|\,\vec p\,'}=(2\pi)^3\,2E_p\,\delta^3(\vec p-\vec p\,')$, it is defined by its overlaps
\begin{equation}
\braket{h|\vec p}=\eta\,\Theta_h(\vec p),\qquad \Theta_h(\vec p)=\begin{cases}1 & \hat p\in h,\\ 0 & \hat p\notin h,\end{cases}
\label{eq:chi_h}
\end{equation}
where $\eta$ is a normalization constant that drops out of the normalized states. The two hemisphere states of a particle are orthogonal and span a two-dimensional subspace of its momentum space, which we map onto a qubit with basis states $\ket{\f}_{\rm q}$ and $\ket{\bk}_{\rm q}$. The two-particle hemisphere states are $\ket{h_1;h_2}=\ket{h_1}\otimes\ket{h_2}$, where
$h_1$ refers to particle 1 and $h_2$ to particle 2, and we define the coarse-grained state $\rho$ of the two qubits through the
matrix elements of $\rho_p$ on them between the corresponding qubit states $\ket{h_1;h_2}_{\rm q}=\ket{h_1}_{\rm q}\otimes\ket{h_2}_{\rm q}$,
\begin{equation}
{}_{\rm q}\langle h_1;h_2|\rho|h_3;h_4\rangle_{\rm q}\propto\langle h_1;h_2|\rho_p|h_3;h_4\rangle,
\label{eq:cg_def}
\end{equation}
normalized to unit trace. The overlap
$\braket{h_1;h_2|\vec p,-\vec p}=\eta^2\,\Theta_{h_1}(\vec p)\,\Theta_{h_2}(-\vec p)$ vanishes unless $\vec p$ points into $h_1$ and $-\vec p$ into $h_2$. Momentum conservation therefore leaves only the elements with $h_2=\bar h_1$ and $h_4=\bar h_3$, where $\bar h$ is the
hemisphere opposite to $h$, and \eq{eq:rho_p} gives
\begin{equation}
{}_{\rm q}\langle h_1;\bar h_1|\rho|h_3;\bar h_3\rangle_{\rm q}\propto\sum_k A^{(k)}_{h_1}A^{(k)*}_{h_3},\qquad
A^{(k)}_h=\int_h d\Omega\;\mathcal M^{(k)}(\Omega).
\label{eq:rho_def}
\end{equation}
The amplitude $A^{(k)}_h$ is the projection of the produced state onto the hemisphere states with particle 1 in $h$ and particle 2
in $\bar h$. The coarse-grained state is described on the $\ket{h;h'}_{\rm q}$ basis, with $h,h'\in\{\f,\bk\}$, and because of momentum conservation only the entries of the subspace spanned by $\ket{\f;\bk}_{\rm q}$ and $\ket{\bk;\f}_{\rm q}$ do not vanish. In the rest of the paper the states $\ket{h_1;h_2}$ that label the coarse-grained state are always these qubit states, and we drop the subscript. With respect to the separation of the two particles, it is nevertheless a genuine two-qubit state, as discussed in paper~I. We give all the matrices in this basis, and denote by $F$ the unnormalized matrix of the coarse-grained state,
\begin{equation}
F=\sum_k\begin{pmatrix}
0&0&0&0\\
0&|A^{(k)}_\f|^2&A^{(k)}_\f A^{(k)*}_\bk&0\\
0&A^{(k)}_\bk A^{(k)*}_\f&|A^{(k)}_\bk|^2&0\\
0&0&0&0
\end{pmatrix},\qquad
\rho=\frac{F}{\operatorname{tr}F} .
\label{eq:F_def}
\end{equation}

\subsection{Quantum-information quantities}

Most of the states we find have the form
\begin{equation}
\rho=\frac12\begin{pmatrix}
0&0&0&0\\
0&1&\kappa&0\\
0&\kappa^*&1&0\\
0&0&0&0
\end{pmatrix},
\label{eq:rho_kappa}
\end{equation}
where $\kappa$ is the coherence between the two configurations of the pair, $\ket{\f;\bk}$ and $\ket{\bk;\f}$. On general grounds, the density matrix of two qubits can be written as~\cite{Fano:1983zz}
\begin{equation}
\rho=\frac14\Big[\mathbf 1\otimes\mathbf 1+\sum_i B^+_i\,\sigma_i\otimes\mathbf 1+\sum_j B^-_j\,\mathbf 1\otimes\sigma_j
+\sum_{ij}C_{ij}\,\sigma_i\otimes\sigma_j\Big],
\label{eq:fano}
\end{equation}
where $\sigma_i$ are the Pauli matrices, with $\sigma_3\ket\f=\ket\f$ and $\sigma_3\ket\bk=-\ket\bk$. The vectors $\vec B^\pm$
are the polarizations of the two qubits and the matrix $C$ contains their correlations. 

The purity $\operatorname{tr}\rho^2$ equals one for a pure state and $1/2$ for the maximal incoherent mixture of $\ket{\f;\bk}$ and $\ket{\bk;\f}$. The
concurrence~\cite{Wootters:1997id} is $\mathcal C=\max(0,r_1-r_2-r_3-r_4)$, where $r_i$ are the square roots, in decreasing
order, of the eigenvalues of $\rho\,(\sigma_2\otimes\sigma_2)\,\rho^*(\sigma_2\otimes\sigma_2)$. As mentioned before, it is a measure of entanglement that vanishes for separable states and equals one for maximally entangled ones. The Horodecki parameter, $\mathfrak m_{12}$, is given by the sum of the two largest eigenvalues
of $C^TC$~\cite{Horodecki:1995nsk}. In a dedicated Bell test, the state violates the CHSH inequality for some choice of the measurement settings if and only
if $\mathfrak m_{12}>1$, and the maximal value of the CHSH operator is $2\sqrt{\mathfrak m_{12}}$. For the state of
\eq{eq:rho_kappa} we have $\vec B^\pm=0$ and $C=\mathrm{diag}(\Re\kappa,\Re\kappa,-1)$, with $C_{12}=-C_{21}=\Im\kappa$, so that
\begin{equation}
\operatorname{tr}\rho^2=\frac{1+|\kappa|^2}{2},\qquad
\mathcal C=|\kappa|,\qquad
\mathfrak m_{12}=1+|\kappa|^2 .
\label{eq:qit}
\end{equation}
The Bell states of \eq{eq:bell} correspond to $\kappa=\pm1$. 

\subsection{Operational meaning of the coarse-graining map}
\label{sec:meaning}

The coarse-graining map of \eq{eq:cg_def} can be written as $\rho_p\mapsto(V\otimes V)\,\rho_p\,(V\otimes V)^\dagger$, where
$V=\sum_h\ket{h}_{\rm q}\!\bra{h}$ maps each hemisphere state onto the state $\ket{h}_{\rm q}$ of a qubit. Its domain is the whole momentum space of the particle. Restricted to the two-dimensional subspace spanned by the normalized hemisphere states, it is an isometry onto the qubit, while it annihilates all the states orthogonal to both of them, so that $V^\dagger V=\sum_h\ket{h}\!\bra{h}$ is the projector onto that subspace. It is a product of
local operations, so that an entangled output certifies the entanglement of
the momentum state. The map, however, does not preserve the trace, since the produced state does not lie entirely in the subspace of the hemisphere states. The diagonal elements of its output are
$\langle h;\bar h|\rho_p|h;\bar h\rangle$, which generally differ from the hemisphere probabilities
$\operatorname{tr}[\Lambda_h\rho_p]$ obtained from the projectors 
\begin{equation}
    \Lambda_h=\int_h\frac{d^3p'}{(2\pi)^3\,2E_{p'}}\,\ket{\vec p\,'}\!\bra{\vec p\,'}, \qquad\Lambda_h\ket{\vec p}=\Theta_h(\vec p)\ket{\vec p}, 
\end{equation}
of particle 1. The two coincide only when the amplitudes are constant over each hemisphere. The values of $\mathcal C$ and
$\mathfrak m_{12}$ given below therefore refer to the coarse-grained state.

Being trace non-conserving, the map keeps only a part of the produced state. We call weight the fraction that it
keeps, that is, the trace of the coarse-grained state for normalized $\ket{h;\bar h}$ and a produced state of unit norm, as in paper~I. Equivalently, $w=\operatorname{tr}[(V^\dagger V\otimes V^\dagger V)\,\rho_p]$ is the probability that the pair is found in the subspace spanned by the hemisphere states, which in the canonical basis is the probability of the $S$ wave and of the odd wave $\operatorname{sgn}(\hat n\cdot\hat p)$, \eq{eq:PS_Psgn}. At fixed total four-momentum the pair states are normalized as $\braket{\vec p,-\vec p\,|\,\vec p\,',-\vec p\,'}=N\,\delta(\Omega-\Omega')$, with $N$ independent of the direction, and the normalized hemisphere state of the pair is $\int_h d\Omega\,\ket{\vec p,-\vec p}/\sqrt{2\pi N}$. The constant $N$ drops out and
\begin{equation}
w=\frac{1}{2\pi}\,\frac{\sum_k\big(|A^{(k)}_{\f}|^2+|A^{(k)}_{\bk}|^2\big)}{\sum_k\int d\Omega\,|\mathcal M^{(k)}|^2} ,
\label{eq:w_gen}
\end{equation}
where the numerator is the trace of the matrix $F$ of \eq{eq:F_def}, so that $w\le1$. 

In Sec.~\ref{sec:pseudospin} we briefly demonstrate an alternative approach to coarse-graining based on the pseudo-spin operators of
paper~I, a discretization that keeps the whole state and leads to a density matrix in which the diagonal elements are the hemisphere probabilities.

We remark that all the observables available at a collider experiment commute with the momentum, hence they are diagonal on the momentum basis. This limitation prevents the observation of particles in momentum superpositions and the direct measurement of the coherence in the off-diagonal elements of the density matrix. The coarse-grained states computed in this paper
are then predictions of the $S$-matrix formalism. We discuss in Sec.~\ref{sec:measurable} what can actually be reconstructed from data.

\subsection{Kinematics conventions and hemisphere integrals}

As in paper~I, the particles of the pair move along the $(\theta,\phi)$ and $(\pi-\theta,\phi+\pi)$ directions in the CM frame. We introduce the abbreviations $c\equiv\cos\theta$ and $s\equiv\sin\theta$. The helicity states of a particle with momentum along $(\theta_p,\phi_p)$ are then obtained from those of a particle moving along the positive direction of the $z$ axis through the rotation $R(\phi_p,\theta_p,-\phi_p)$~\cite{Jacob:1959at}. As mentioned before, different choices for the third argument of the rotation matrix are possible, and lead to different results as they inherently refer to different choices of the transverse axes. 

We consider two choices of hemispheres, along the beam and transverse to it, which define the following integration intervals used in the coarse-graining procedure:
\begin{align}
\hat n=\hat z:&\quad \f:\ c\in[0,1],\ \phi\in[0,2\pi],\qquad \bk:\ c\in[-1,0],\ \phi\in[0,2\pi],\\
\hat n=\hat y:&\quad \f:\ c\in[-1,1],\ \phi\in[0,\pi],\qquad \bk:\ c\in[-1,1],\ \phi\in[\pi,2\pi].
\end{align}
Choosing the $x$ axis for the hemispherical projections gives the same results as for the $y$ axis. 

The azimuthal integrals over a hemisphere,
$\Phi_h(\nu)=\int_h d\phi\,e^{i\nu\phi}$, are
\begin{equation}
\hat n=\hat y:\quad
\Phi_{\f}(\nu)=-\Phi_{\bk}(\nu)=\frac{2i}{\nu}\ (\nu\ \text{odd}),\qquad
\Phi_{\f}(0)=\Phi_{\bk}(0)=\pi,\qquad
\Phi_{\f,\bk}(\nu)=0\ (\nu\neq0\ \text{even}),
\end{equation}
\begin{equation}
\hat n=\hat z:\quad \Phi_{\f}(\nu)=\Phi_{\bk}(\nu)=2\pi\,\delta_{\nu0}.
\end{equation}
Hence, for the $y$ axis, an amplitude with an odd azimuthal mode $e^{i\nu\phi}$ contributes a vector $(A_\f,A_\bk)\propto(1,-1)$, a
mode with $\nu=0$ contributes a vector proportional to $(1,1)$, and the even modes with $\nu\neq0$ drop out. For the $z$ axis only
$\nu=0$ survives. This fact determines most of the results below.

\section{Higgs boson decay into $Z$ bosons}
\label{sec:hzz}

We begin with the decay of the Higgs boson into two $Z$ bosons, in the rest frame of the former. We take $Z_1$, of invariant mass $m_1$, along $(\theta,\phi)$ and $Z_2$, of
invariant mass $m_2$, along $(\pi-\theta,\phi+\pi)$. Since $m_H<2m_Z$, one of the two $Z$ bosons is off-shell. The magnitude of the
momentum is
\begin{equation}
|\vec p|=\frac{\lambda^{1/2}(m_H^2,m_1^2,m_2^2)}{2m_H},\qquad
\lambda(a,b,c)=a^2+b^2+c^2-2ab-2ac-2bc ,
\end{equation}
and the energies of the two $Z$ bosons are $E_{1,2}=\sqrt{|\vec p|^2+m_{1,2}^2}$.

\subsection{Helicity amplitudes}

The vertex of the Standard Model, $i\,(g\,m_Z/c_W)\,g^{\mu\nu}$, where $g$ is the weak coupling and $c_W$ the cosine of the weak
mixing angle, gives the amplitude
\begin{equation}
    \mathcal M_{\lambda_1\lambda_2}=(g\,m_Z/c_W)\,\epsilon^*_\mu(p_1,\lambda_1)\,\epsilon^{*\mu}(p_2,\lambda_2) 
\end{equation}
for $Z$ bosons of helicities $\lambda_1$ and $\lambda_2$. With the conventions of Sec.~\ref{sec:method}, the polarization vectors of a $Z$ boson
of mass $m_i$, energy $E_i$ and momentum $\vec p_i$ along $(\theta_p,\phi_p)$ are
\begin{align}
\epsilon^\mu(p_i,0)&=\frac{1}{m_i}\big(|\vec p|,\,E_i\,\hat p_i\big),\nonumber\\
\epsilon^\mu(p_i,\pm1)&=\frac{e^{\pm i\phi_p}}{\sqrt2}\big(0,\,\mp\cos\theta_p\cos\phi_p+i\sin\phi_p,\,
\mp\cos\theta_p\sin\phi_p-i\cos\phi_p,\,\pm\sin\theta_p\big),
\label{eq:pol_vectors}
\end{align}
where the phase $e^{\pm i\phi_p}$ is the one brought by the third Euler angle of the rotation $R(\phi_p,\theta_p,-\phi_p)$. With
$(\theta_p,\phi_p)=(\theta,\phi)$ for $Z_1$ and $(\pi-\theta,\phi+\pi)$ for $Z_2$, the amplitudes are
\begin{equation}
\mathcal M_{\pm\pm}=\frac{g\,m_Z}{c_W}\,e^{\mp2i\phi},\qquad
\mathcal M_{00}=\frac{g\,m_Z}{c_W}\,\gamma,\qquad
\gamma\equiv\frac{m_H^2-m_1^2-m_2^2}{2\,m_1m_2},\qquad
\mathcal M_{\lambda_1\neq\lambda_2}=0 .
\label{eq:hzz_amps}
\end{equation}
The longitudinal amplitude comes from $\epsilon^*(p_1,0)\cdot\epsilon^*(p_2,0)=(|\vec p|^2+E_1E_2)/(m_1m_2)=p_1\cdot p_2/(m_1m_2)$,
and $m_H^2=(p_1+p_2)^2=m_1^2+m_2^2+2\,p_1\cdot p_2$ gives the expression of $\gamma$ in \eq{eq:hzz_amps}. The parameter $\gamma$ is positive, since it is the Lorentz factor of each $Z$ boson in the rest frame of the other, so that $\gamma\ge1$, with $\gamma=1$ only at
the threshold $m_1+m_2=m_H$.

The amplitudes do not depend on $\theta$. The longitudinal amplitude is isotropic, whereas the transverse ones carry the azimuthal modes
$\nu=\mp2$, which are the phases that the rotations $R(\phi_p,\theta_p,-\phi_p)$ give to the helicity states of the two $Z$ bosons.
The sum over the helicities gives $\sum_{\lambda}|\mathcal M_{\lambda\lambda}|^2=(g^2m_Z^2/c_W^2)\,(2+\gamma^2)$.

\subsection{Coarse-grained state}

The coarse-grained state follows from the hemisphere integrals $A^{(\lambda)}_h=\int_h d\Omega\,\mathcal M_{\lambda\lambda}$ of
\eq{eq:rho_def}, where the label $k$ is the common helicity $\lambda$ of the two $Z$ bosons. The phase $e^{\mp2i\phi}$ is even under $\vec p\to-\vec p$, that is, under $\phi\to\phi+\pi$, so that the
two hemispheres of any axis $\hat n$ give the same integral, and their sum, the integral over the whole sphere, vanishes. The contribution of transverse amplitudes is then 
\begin{equation}
A^{(\pm\pm)}_\f=A^{(\pm\pm)}_\bk=\frac{g\,m_Z}{c_W}\int_h d\Omega\;e^{\mp2i\phi}=0 .
\end{equation}
The longitudinal amplitude, instead, is constant and any hemisphere subtends a solid angle $2\pi$, so that
\begin{equation}
A^{(00)}_\f=A^{(00)}_\bk=2\pi\,\mathcal M_{00}=2\pi\,\frac{g\,m_Z}{c_W}\,\gamma .
\end{equation}
The matrix $F$ of \eq{eq:F_def} then receives a contribution only from $\lambda=0$, and all its nonzero elements are equal to
$|A^{(00)}_\f|^2$:
\begin{equation}
F(m_1,m_2)=\big|2\pi\,\mathcal M_{00}\big|^2
\begin{pmatrix}
0&0&0&0\\
0&1&1&0\\
0&1&1&0\\
0&0&0&0
\end{pmatrix},\qquad
\big|2\pi\,\mathcal M_{00}\big|^2=(2\pi)^2\,\frac{g^2m_Z^2}{c_W^2}\,\gamma^2 .
\label{eq:F_hzz}
\end{equation}
The normalized state is therefore the Bell state
\begin{equation}
\rho=\ket{\Psi^+}\!\bra{\Psi^+},\qquad \operatorname{tr}\rho^2=1,\qquad \mathcal C=1,\qquad \mathfrak m_{12}=2,
\end{equation}
for every axis $\hat n$ and every pair of invariant masses. The integration over $m_1$ and $m_2$ with the Breit--Wigner weights
$P(m^2)=\frac1\pi\,m_Z\Gamma_Z/[(m^2-m_Z^2)^2+m_Z^2\Gamma_Z^2]$, where $\Gamma_Z$ is the width of the $Z$ boson, and with the
two-body phase-space factor $|\vec p|/m_H^2$,
\begin{equation}
\rho\propto\int dm_1^2\,dm_2^2\;P(m_1^2)\,P(m_2^2)\;\frac{|\vec p|}{m_H^2}\,\gamma^2\,
\begin{pmatrix}
0&0&0&0\\
0&1&1&0\\
0&1&1&0\\
0&0&0&0
\end{pmatrix},
\end{equation}
leaves the state unchanged, as the weights only set the rate.

With $\operatorname{tr}F=2\,|2\pi\mathcal M_{00}|^2$ and the integral of
$\sum_\lambda|\mathcal M_{\lambda\lambda}|^2$ over the sphere, the weight of \eq{eq:w_gen} is
\begin{equation}
w=\frac{\gamma^2}{2+\gamma^2},
\label{eq:w_hzz}
\end{equation}
and equals $0.41$, for $(m_1,m_2)=(m_Z,30\text{ GeV})$, and $0.69$ after the average over the Breit--Wigner distributions with
$m_{1,2}>12$~GeV. The diagonal elements of $F$ account only for the longitudinal $Z$ bosons, whereas the hemisphere probabilities, equal
to $1/2$ by symmetry, receive contributions from all the helicities. The value $\mathcal C=1$ reflects the fact that the hemisphere state, a uniform superposition of the directions, matches the isotropic amplitude of the longitudinal $Z$ bosons, the only one that the projection keeps.


As discussed in Sec.~\ref{sec:measurable}, the coarse-grained state cannot be reconstructed from data. The sensitivities estimated in
Ref.~\cite{Aguilar-Saavedra:2025njw} for $H\to ZZ\to4\ell$ do not contradict this conclusion, and the work provides a discretization procedure alternative to the one we utilize, a partition of the directions of each $Z$ boson into 8 to 32 cells of equal solid angle. The results on entanglement of the coherent state predicted by the theory, which rely on the computation of the off-diagonal elements of the momentum density matrix as functions of the decay
amplitudes extracted from the angular distributions of the leptons, align with the ones found with our methodology. As stressed also in Ref.~\cite{Aguilar-Saavedra:2025njw}, the same data do not allow one to discriminate the discretized state from an incoherent mixture of momentum states with weights matching the diagonal entries of the above density matrix. 

\section{Top-quark pair production}
\label{sec:ttbar}

We now turn to top-quark pair production, in which the two partonic channels have different azimuthal structures and the parton
luminosities enter the state. We work in the $t\bar t$ rest frame with parton 1 along $+\hat z$. Particle 1 is the $\bar t$, with
helicity $s_1$, and particle 2 is the $t$, with helicity $s_2$. We define
\begin{equation}
\beta=\sqrt{1-\frac{4m_t^2}{\shat}},\qquad
D_\pm=1\pm\beta c ,
\end{equation}
where $\sqrt{\shat}$ is the partonic CM energy, $m_t$ the mass of the top quark and $\beta$ its velocity. The quantities $D_\pm$
are, up to a factor, the denominators of the top-quark propagators in $gg\to t\bar t$. 

\subsection{Helicity amplitudes}

\paragraph{$q\bar q\to t\bar t$.}
We write $\mathcal M=g_s^2\,T^a_{ij}T^a_{kl}\,\mathcal A$, where $g_s$ is the strong coupling and $T^a$ are the generators of
$SU(3)$ in the fundamental representation, with the color indices $i,j$ of the initial quarks and $k,l$ of the top quarks. We
denote by $(r_1,r_2)$ the helicities of the antiquark, which moves along $+\hat z$, and of the quark. The non-vanishing amplitudes $\mathcal A_{s_1s_2}$ are
\begin{align}
(r_1r_2)=(-+):&\quad \mathcal A_{-+}=e^{-i\phi}(1+c),\quad \mathcal A_{+-}=e^{-i\phi}(c-1),\nonumber\\
&\quad \mathcal A_{--}=\sqrt{1-\beta^2}\,s,\quad \mathcal A_{++}=-e^{-2i\phi}\sqrt{1-\beta^2}\,s,\\
(r_1r_2)=(+-):&\quad \mathcal A_{-+}=e^{i\phi}(c-1),\quad \mathcal A_{+-}=e^{i\phi}(c+1),\nonumber\\
&\quad \mathcal A_{--}=e^{2i\phi}\sqrt{1-\beta^2}\,s,\quad \mathcal A_{++}=-\sqrt{1-\beta^2}\,s .
\end{align}
Notice that these are the amplitudes of $e^+e^-\to\tau^+\tau^-$ of paper~I, with $m_\tau$ replaced by $m_t$. The sum over the
colors gives a factor 2 and the average a factor $1/36$. Both orientations of the $q\bar q$ pair contribute in $pp$ collisions, and
they give identical coarse-grained matrices.
\paragraph{$gg\to t\bar t$.}
We use the color decomposition
\begin{equation}
\mathcal M=g_s^2\left[(T^aT^b)_{ij}\,A_1+(T^bT^a)_{ij}\,A_2\right],\qquad
C_{\rm col}=\begin{pmatrix}16/3&-2/3\\-2/3&16/3\end{pmatrix},
\end{equation}
where $a$ and $b$ are the colors of the two gluons, $i$ and $j$ those of the top quarks, and $C_{\rm col}$ is the matrix of the
color sums of the two structures, with $\operatorname{tr}(T^aT^bT^bT^a)=16/3$ on the diagonal and
$\operatorname{tr}(T^aT^bT^aT^b)=-2/3$ off the diagonal. Every amplitude has the form $A_1=N/D_+$ and
$A_2=N/D_-$, with the numerators $N$ given in Table~\ref{tab:gg} for the helicities $\lambda_{1,2}$ of the gluons. The amplitudes
reproduce the spin- and color-averaged squared matrix element~\cite{Gluck:1977zm,Combridge:1978kx}
\begin{equation}
\frac{\overline{|\mathcal M|^2}}{g_s^4}=\left(\frac{1}{6\tau_1\tau_2}-\frac38\right)\left(\tau_1^2+\tau_2^2+(1-\beta^2)-\frac{(1-\beta^2)^2}{4\tau_1\tau_2}\right),
\qquad \tau_{1,2}=\frac{m_t^2-t,u}{\shat},
\end{equation}
where $t$ and $u$ are the Mandelstam variables. The amplitudes also satisfy the Ward identity, $\epsilon_1\to k_1$, separately for $A_1$ and $A_2$.
Notice that no $gg$ amplitude contains a mode independent of $\phi$: they all carry $e^{i\nu\phi}$ with $\nu=\pm1,\pm2,\pm3$.

\begin{table}[t]
\centering
\begin{tabular}{@{}cc|c@{\qquad}cc|c@{}}
\toprule
$(\lambda_1\lambda_2)$ & $(s_1s_2)$ & $N$ & $(\lambda_1\lambda_2)$ & $(s_1s_2)$ & $N$\\
\midrule
$(--)$ & $(--)$ & $-\sqrt{1-\beta^2}(1+\beta)\,e^{i\phi}$ & $(-+)$ & $(--)$ & $\phantom{-}\beta\sqrt{1-\beta^2}\,s^2\,e^{-i\phi}$\\
$(--)$ & $(++)$ & $-\sqrt{1-\beta^2}(1-\beta)\,e^{-i\phi}$ & $(-+)$ & $(++)$ & $-\beta\sqrt{1-\beta^2}\,s^2\,e^{-3i\phi}$\\
$(++)$ & $(--)$ & $\phantom{-}\sqrt{1-\beta^2}(1-\beta)\,e^{i\phi}$ & $(+-)$ & $(--)$ & $\phantom{-}\beta\sqrt{1-\beta^2}\,s^2\,e^{3i\phi}$\\
$(++)$ & $(++)$ & $\phantom{-}\sqrt{1-\beta^2}(1+\beta)\,e^{-i\phi}$ & $(+-)$ & $(++)$ & $-\beta\sqrt{1-\beta^2}\,s^2\,e^{i\phi}$\\
$(\lambda\lambda)$ & $(\pm\mp)$ & $0$ & $(-+)$ & $(-+)$ & $\phantom{-}\beta(1+c)\,s\,e^{-2i\phi}$\\
 & & & $(-+)$ & $(+-)$ & $-\beta(1-c)\,s\,e^{-2i\phi}$\\
 & & & $(+-)$ & $(-+)$ & $-\beta(1-c)\,s\,e^{2i\phi}$\\
 & & & $(+-)$ & $(+-)$ & $\phantom{-}\beta(1+c)\,s\,e^{2i\phi}$\\
\bottomrule
\end{tabular}
\caption{Numerators $N$ of the color-ordered helicity amplitudes of $gg\to t\bar t$, $A_1=N/D_+$ and $A_2=N/D_-$, for the
helicities $(\lambda_1\lambda_2)$ of the gluons and $(s_1s_2)$ of the $\bar t$ and of the $t$.}
\label{tab:gg}
\end{table}

\subsection{Partonic coarse-grained matrices}

The matrices $F$ of the two channels follow from \eq{eq:F_def}, with the sum over $k$ running over the helicities and colors of
the initial and final states. We weight this sum as in the differential cross section,
$d\hat\sigma/d\Omega=\frac{\beta}{64\pi^2\shat}\,\overline{|\mathcal M|^2}$, where the bar denotes the sum over the final
helicities and colors and the average over the initial ones, so that the two channels can be added with the parton luminosities.
We factor out $g_s^4=(4\pi\alpha_s)^2$ and define
\begin{equation}
v(\shat)=\frac{\beta}{576\pi^2\shat},\qquad \xi(\shat)=\frac{\pi^4(1-\beta^2)}{4}.
\end{equation}

\paragraph{$y$ (or $x$) hemispheres.}
For $q\bar q\to t\bar t$ with $(r_1r_2)=(-+)$, the azimuthal integrals of Sec.~\ref{sec:method} and the polar integrals above give
the hemisphere-integrated amplitudes $(A_\f,A_\bk)$
\begin{equation}
\mathcal A_{-+}:\ -4i\,(1,-1),\qquad \mathcal A_{+-}:\ 4i\,(1,-1),\qquad
\mathcal A_{--}:\ \frac{\pi^2\sqrt{1-\beta^2}}{2}\,(1,1),\qquad \mathcal A_{++}:\ (0,0),
\end{equation}
and the configuration $(+-)$ gives the same, up to a sign, with the roles of $\mathcal A_{--}$ and $\mathcal A_{++}$ exchanged. The sum over
the two configurations gives $\sum_k|A^{(k)}_\f|^2=\sum_k|A^{(k)}_\bk|^2=64+\pi^4(1-\beta^2)/2$ and
$\sum_kA^{(k)}_\f A^{(k)*}_\bk=\pi^4(1-\beta^2)/2-64$. The color factor $2/36$ and the flux factor
$\beta/(64\pi^2\shat)$ then lead to \eq{eq:Fqq} below. For $gg\to t\bar t$ only the odd modes of Table~\ref{tab:gg} contribute, each
with $(A_\f,A_\bk)\propto(1,-1)$. The amplitudes with equal gluon helicities contribute
$16\,(1-\beta^2)(1+\beta^2)L^2$ to $\sum_k|A^{(k)}_\f|^2$, those with opposite gluon helicities contribute
$\frac{80}{9}\,\beta^2(1-\beta^2)J^2$, and the color factor
$\frac{28}{3}\cdot\frac{1}{256}$ and the flux factor lead to \eq{eq:Fgg}. The partonic coarse-grained matrices are
\begin{align}
F^{(y)}_{gg}(\shat)&=f_{gg}(\shat)\begin{pmatrix}
0&0&0&0\\
0&1&-1&0\\
0&-1&1&0\\
0&0&0&0
\end{pmatrix},\qquad
f_{gg}(\shat)=\frac{7\beta (1-\beta^2)}{768\pi^2\shat}\left[(1+\beta^2)L^2+\frac{5\,(2-(1-\beta^2)L)^2}{9\,\beta^2}\right],
\label{eq:Fgg}\\
F^{(y)}_{q\bar q}(\shat)&=v(\shat)\begin{pmatrix}
0&0&0&0\\
0&32+\xi&\xi-32&0\\
0&\xi-32&32+\xi&0\\
0&0&0&0
\end{pmatrix}.
\label{eq:Fqq}
\end{align}
The $gg$ state is exactly $\ket{\Psi^-}$ for every $\shat$, because only the odd azimuthal modes survive. The normalized $q\bar q$
state has, instead,
\begin{equation}
\kappa_{q\bar q}=1-\frac{256}{128+\pi^4(1-\beta^2)},\qquad
\mathcal C_{q\bar q}=\frac{256}{128+\pi^4(1-\beta^2)}-1 ,
\end{equation}
which is the result found for $\tau$ pairs in paper~I, with the velocity of the $\tau$ leptons replaced by that of the top quarks. The $q\bar q$ amplitudes contain both
kinds of modes: the helicity-conserving ones, with $\nu=\mp1$, give $\ket{\Psi^-}$, the helicity-flip ones with $\nu=0$ give
$\ket{\Psi^+}$, and the state is a mixture whose composition depends on $m_t^2/\shat$. It goes from
$\mathcal C_{q\bar q}=0.15$ at $m_{t\bar t}=350$~GeV to $\ket{\Psi^-}$ as $\beta\to1$.
\paragraph{$z$ hemispheres.}
In this case we find
\begin{equation}
F^{(z)}_{gg}(\shat)=0,\qquad
F^{(z)}_{q\bar q}(\shat)=v(\shat)\,\xi(\shat)\begin{pmatrix}
0&0&0&0\\
0&1&1&0\\
0&1&1&0\\
0&0&0&0
\end{pmatrix}.
\end{equation}
The $q\bar q$ state is exactly $\ket{\Psi^+}$ and arises only from the helicity-flip amplitudes, which contribute at
$O(m_t^2/\shat)$. The $gg$ contribution vanishes identically.

\subsection{Hadronic state}

The partonic channels and the partonic energies combine incoherently, so that the state of the pair in $pp$ collisions is
\begin{equation}
\rho_{pp}\propto\int_{4m_t^2}^{S}d\shat\;\alpha_s^2(\mu)\left[\frac{d\mathcal L_{gg}}{d\shat}\,F_{gg}(\shat)
+\frac{d\mathcal L_{q\bar q}}{d\shat}\,F_{q\bar q}(\shat)\right],
\label{eq:rho_pp}
\end{equation}
with the parton luminosities
\begin{align}
\frac{d\mathcal L_{gg}}{d\shat}&=\frac1S\int_\tau^1\frac{dx}{x}\,g(x,\mu)\,g\!\left(\tfrac{\tau}{x},\mu\right),\\
\frac{d\mathcal L_{q\bar q}}{d\shat}&=\frac1S\sum_q\int_\tau^1\frac{dx}{x}\left[q(x,\mu)\,\bar q\!\left(\tfrac{\tau}{x},\mu\right)+\bar q(x,\mu)\,q\!\left(\tfrac{\tau}{x},\mu\right)\right],
\end{align}
where $g$, $q$ and $\bar q$ are the parton distribution functions of the proton at the factorization scale $\mu$, $\sqrt S$ is the
collider energy and $\tau=\shat/S$. For a fixed
$\alpha_s$ the coupling drops out of the normalized state. For the $y$ axis $\rho^{(y)}_{pp}$ has the form of \eq{eq:rho_kappa} with
\begin{equation}
\kappa=\frac{-W_{gg}+W^{-}_{q\bar q}}{W_{gg}+W^{+}_{q\bar q}},\qquad
W_{gg}=\int d\shat\,\frac{d\mathcal L_{gg}}{d\shat}\,f_{gg},\qquad
W^{\pm}_{q\bar q}=\int d\shat\,\frac{d\mathcal L_{q\bar q}}{d\shat}\,v\,(\xi\pm32).
\label{eq:kappa_pp}
\end{equation}
For the $z$ axis only the $q\bar q$ channel contributes and $\rho^{(z)}_{pp}=\ket{\Psi^+}\!\bra{\Psi^+}$, independently of the
parton distributions. Notice that the assignment to the $y$ hemispheres is invariant under boosts along the beam, so that it is the
same in the laboratory and in the $t\bar t$ rest frame. The assignment to the $z$ hemispheres is not.

\subsection{Numerical evaluation}

We evaluate \eq{eq:kappa_pp} with the PDF4LHC21 luminosities~\cite{PDF4LHCWorkingGroup:2022cjn} for the $gg$ and the $u\bar u$,
$d\bar d$ and $s\bar s$ channels, tabulated in $m_{t\bar t}=\sqrt{\shat}$ with $d\shat=2m_{t\bar t}\,dm_{t\bar t}$, at
$\sqrt S=14$~TeV and with the factorization scale $\mu=m_{t\bar t}$, for $m_t=172.5$~GeV. We keep $\alpha_s$ fixed, so that it drops
out of the normalized state. With $\alpha_s(m_{t\bar t})$ in the integrals the inclusive $\kappa$ given below changes from $-0.881$
to $-0.879$. The $c\bar c$ and $b\bar b$ channels, which we neglect, add $6\%$ to the $q\bar q$ luminosity at threshold and would
shift the inclusive $\kappa$ to $-0.876$. We checked the normalization against the leading-order cross section: the same luminosities give
$\sigma(pp\to t\bar t)\simeq530$~pb for $\alpha_s=0.108$, with a $q\bar q$ fraction of $14\%$.

\begin{figure}[t]
\centering
\includegraphics[width=0.63\linewidth]{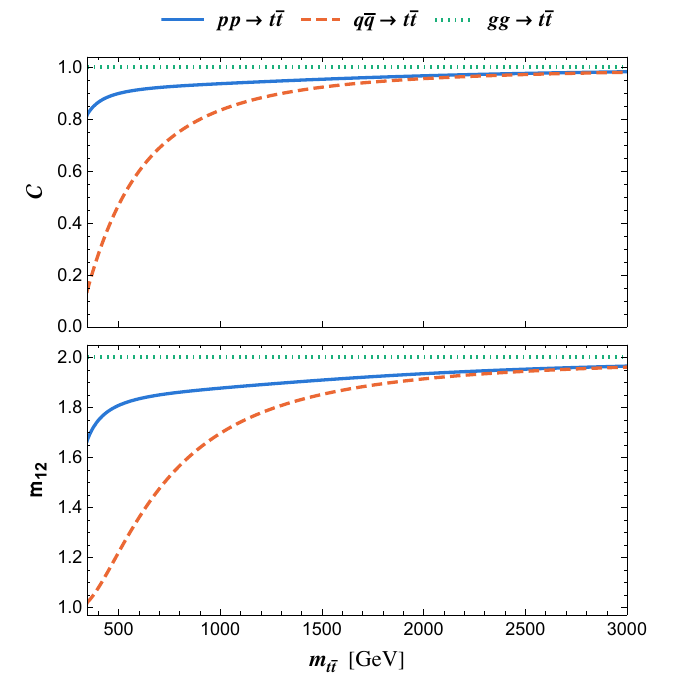}
\caption{Concurrence $\mathcal C$ (top) and Horodecki parameter $\mathfrak m_{12}$ (bottom) of the coarse-grained momentum
state of $t\bar t$ pairs for the $y$ hemispheres, as functions of $m_{t\bar t}$, for $m_t=172.5$~GeV. The solid line is
$pp\to t\bar t$ at fixed $m_{t\bar t}$ with the PDF4LHC21 luminosities, the dashed line is the partonic process
$q\bar q\to t\bar t$, and the dotted line is the partonic process $gg\to t\bar t$, which gives the Bell state $\ket{\Psi^-}$ at all
energies.}
\label{fig:ttbar}
\end{figure}

Table~\ref{tab:lhc} gives the results for the $y$ hemispheres. Inclusively we find
\begin{equation}
\kappa=-0.881,\qquad \mathcal C=0.881,\qquad \mathfrak m_{12}=1.78,\qquad \operatorname{tr}\rho^2=0.89 .
\end{equation}
Both channels give a negative off-diagonal element. The concurrence is smallest near threshold, where the $q\bar q$ state is closest
to separable, and grows with $m_{t\bar t}$. Figure~\ref{fig:ttbar} shows $\mathcal C$ and $\mathfrak m_{12}$ at fixed
$m_{t\bar t}$, obtained from \eq{eq:kappa_pp} without the integration over $\shat$, together with the partonic $q\bar q$ and $gg$
states. The concurrence rises from $0.82$ at threshold to $0.94$ at $1$~TeV and $0.98$ at $3$~TeV, while the first bin of Table~\ref{tab:lhc}, which averages over $345$--$400$~GeV, gives $0.85$. The weight of the $q\bar q$
channel in the coarse-grained state grows with $m_{t\bar t}$ and is larger than its share of the cross section, because the coarse
graining suppresses the $gg$ channel: $f_{gg}$ in \eq{eq:Fgg} is $O(m_t^2/\shat)$, whereas the $q\bar q$ matrix in \eq{eq:Fqq}
contains the $O(1)$ term $32\,v$.

\begin{table}[t]
\centering
\begin{tabular}{@{}ccccc@{}}
\toprule
$m_{t\bar t}$ [GeV] & $\kappa$ & $\mathcal C$ & $\mathfrak m_{12}$ & $W^+_{q\bar q}/(W_{gg}+W^+_{q\bar q})$\\
\midrule
inclusive    & $-0.881$ & 0.881 & 1.776 & 0.20\\
345--400     & $-0.846$ & 0.846 & 1.716 & 0.20\\
400--500     & $-0.882$ & 0.882 & 1.778 & 0.19\\
500--600     & $-0.905$ & 0.905 & 1.820 & 0.20\\
600--800     & $-0.919$ & 0.919 & 1.845 & 0.24\\
800--1000    & $-0.931$ & 0.931 & 1.867 & 0.33\\
1000--1500   & $-0.942$ & 0.942 & 1.887 & 0.45\\
1500--2500   & $-0.960$ & 0.960 & 1.921 & 0.68\\
$>2500$      & $-0.980$ & 0.980 & 1.961 & 0.88\\
\bottomrule
\end{tabular}
\caption{Coarse-grained momentum state of $t\bar t$ pairs for the $y$ hemispheres with the PDF4LHC21 luminosities, inclusively and
in bins of $m_{t\bar t}$. The last column is the fraction of the normalization of the coarse-grained state that comes from the
$q\bar q$ channel, which differs from the fraction of the cross section.}
\label{tab:lhc}
\end{table}

\subsection{Pseudo-spin operators}
\label{sec:pseudospin}

The hemisphere states keep only a part of the produced state. In paper~I we introduced a second
discretization, which keeps all of it, and we give here its results for $t\bar t$ pairs. The pseudo-spin operators of each particle
are $\sigma_z=\Lambda_\f-\Lambda_\bk$, built from the hemisphere projectors $\Lambda_h$ of Sec.~\ref{sec:meaning},
the inversion $\sigma_x$ of the momentum at fixed spin label, and $\sigma_y=i\sigma_x\sigma_z$. The state of the two momentum
qubits is the partial trace over the remaining degrees of freedom. It has the form of \eq{eq:rho_kappa}, with the measured
hemisphere probabilities on the diagonal and
\begin{equation}
\kappa=\frac{\int_\f d\Omega\,\sum_k\mathcal M^{(k)}(\Omega)\,\mathcal M^{(k)*}(-\Omega)}{\int_\f d\Omega\,\sum_k|\mathcal M^{(k)}(\Omega)|^2},
\label{eq:kappa_ps}
\end{equation}
where $-\Omega$ is the direction opposite to $\Omega$ and the sum runs over all the helicities and colors. For both partonic
channels the integrand of the numerator does not depend on $\phi$ and is even in $c$, that is, it is even under $\vec p\to-\vec p$, and so is that of the denominator. The integral of such a function over a hemisphere is half of its integral over the sphere, whatever the axis, so that $\kappa$ is the same for any choice
of hemispheres. We find
\begin{equation}
\kappa_{q\bar q}=-\frac{\beta^2}{3-\beta^2},\qquad
\kappa_{gg}=\frac{17\beta^2-11-2\,(1-\beta^2)(4\beta^2-1)\,L}{(33-18\beta^2+\beta^4)\,L-59+31\beta^2},
\label{eq:kappa_ps_tt}
\end{equation}
where $L$ is the polar integral defined above and the denominator of $\kappa_{gg}$ is proportional to the total cross section. The
first expression is the result of paper~I for $\tau$ pairs. The $q\bar q$ state goes from
the classical mixture at threshold to $\kappa_{q\bar q}=-1/2$ at high energy. The $gg$ state does the opposite. It is
$\ket{\Psi^-}$ at threshold, where $\kappa_{gg}=-1$, and it loses its coherence as the energy grows: $\kappa_{gg}=-0.27$ at
$m_{t\bar t}=500$~GeV, $\kappa_{gg}=0$ at $793$~GeV and $\kappa_{gg}=+0.09$ at $2$~TeV.

In $pp$ collisions the two channels combine with the weights of the cross section,
\begin{equation}
\kappa_{pp}=\frac{\int d\shat\left[\frac{d\mathcal L_{gg}}{d\shat}\,\hat\sigma_{gg}\,\kappa_{gg}+\frac{d\mathcal L_{q\bar q}}{d\shat}\,\hat\sigma_{q\bar q}\,\kappa_{q\bar q}\right]}
{\int d\shat\left[\frac{d\mathcal L_{gg}}{d\shat}\,\hat\sigma_{gg}+\frac{d\mathcal L_{q\bar q}}{d\shat}\,\hat\sigma_{q\bar q}\right]},
\end{equation}
where $\hat\sigma_{gg}$ and $\hat\sigma_{q\bar q}$ are the leading-order partonic cross sections. With the luminosities used above
we find $\kappa_{pp}=-0.32$ inclusively, and $-0.60$, $-0.38$, $-0.20$ and $-0.09$ in the first four bins of Table~\ref{tab:lhc},
while $|\kappa_{pp}|\le0.04$ above $800$~GeV. The concurrence of the momentum state of the whole $t\bar t$ sample is therefore
$0.32$, against $0.88$ for the hemisphere states, and the entanglement is concentrated near threshold. The two discretizations
probe different properties of the same state, as discussed in paper~I. For $H\to ZZ^*$, instead,
the two discretizations agree: all the amplitudes of \eq{eq:hzz_amps} are even under the inversion, so that \eq{eq:kappa_ps} gives
$\kappa=1$, that is, $\ket{\Psi^+}$.

\section{Joint states of momenta and spins}
\label{sec:joint}

In the previous sections the spins were traced out. We now keep them and construct the joint state of the hemisphere-discretized
momenta and the spins. Each particle carries a hemisphere qubit $h\in\{\f,\bk\}$ and a spin degree of freedom $s$, a qubit for the
top quarks and a qutrit for the $Z$ bosons, which we order as $(h_1,s_1;h_2,s_2)$. For each unobserved label $k$ (the helicities
and colors of the initial state and the colors of the final state) the state is
\begin{equation}
\ket{\psi_k}=\sum_h\sum_{s_1s_2}A^{(k)}_{s_1s_2}(h)\,\ket{h;\bar h}\otimes\ket{s_1s_2},\qquad
A^{(k)}_{s_1s_2}(h)=\int_h d\Omega\,\mathcal M^{(k)}_{s_1s_2}(\Omega),
\label{eq:joint_def}
\end{equation}
and the joint state is $\rho\propto\sum_k\ket{\psi_k}\!\bra{\psi_k}$, with the same weights as in \eq{eq:rho_def}. The trace over
$s_1$ and $s_2$ gives back the momentum states of the previous sections, whose Bell states we denote in the following by
$\ket{\Psi^\pm}_p$.

The spin label in \eq{eq:joint_def} is attached to an integral over directions, which requires identifying the spin states at
different momenta. We compare the two choices introduced in Sec.~\ref{sec:intro} and call helicity and canonical bases the sets of spin states
that the two formalisms define. The helicity basis is the one used so far, with the conventions of Sec.~\ref{sec:method}. In the
canonical basis, instead, the spin is quantized along the beam axis $\hat z$ for all momenta, and the states are obtained from
those of the rest frame by a pure boost. For the top quarks they are the spinors
\begin{equation}
u(p,\sigma)=\begin{pmatrix}\sqrt{p\cdot\sigma}\,\xi_\sigma\\ \sqrt{p\cdot\bar\sigma}\,\xi_\sigma\end{pmatrix},\qquad
\sqrt{p\cdot\sigma}=\frac{E+m_t-\vec p\cdot\vec\sigma}{\sqrt{2(E+m_t)}},\qquad
\sqrt{p\cdot\bar\sigma}=\frac{E+m_t+\vec p\cdot\vec\sigma}{\sqrt{2(E+m_t)}},
\end{equation}
where $\xi_\sigma$ are the two-component spinors with spin $\sigma$ along $\hat z$. For a $Z$ boson of mass $m_i$ they are the
polarization vectors
\begin{equation}
\epsilon^\mu(p,\sigma)=\Big(\frac{\vec p\cdot\vec e_\sigma}{m_i},\;\vec e_\sigma+\frac{\vec p\,(\vec p\cdot\vec e_\sigma)}{m_i(E+m_i)}\Big),
\end{equation}
where $\vec e_\sigma$ are the polarization vectors of a $Z$ boson at rest with spin $\sigma$ along $\hat z$. The two bases are
related at each momentum by a rotation of the spins, the Wigner rotation of the helicity frame. Hence they give the same cross
sections and the same spin correlations at fixed momentum, which we verified point by point. The rotation, however, depends on
the direction and does not commute with the integration over a hemisphere.

Notice that even the canonical basis refers to a frame. Under boosts the spins undergo Wigner rotations that depend on the momentum,
so that the decomposition into momentum and spin, and the entanglement across it, depend on the frame~\cite{Peres:2002ip}. Our
results in the canonical basis refer to the rest frame of the $t\bar t$ pair or of the Higgs boson. In $pp$ collisions the
laboratory frame is related to it by a boost along the beam, which induces a non-trivial Wigner rotation for the top quarks that do
not move along the beam. As a consequence, the joint state in the canonical basis of the laboratory differs from the one computed
here. The assignment to the $y$ hemispheres, instead, is not affected.

In the canonical basis the amplitudes $\mathcal M_{s_1s_2}$, collected in a vector of the spin space of the pair, separate into orbital and spin parts,
\begin{equation}
\sum_{s_1s_2}\mathcal M_{s_1s_2}(\Omega)\,\ket{s_1s_2}=\sum_{L,m_L,S,m_S} a_{L m_L S m_S}\,Y_{L m_L}(\Omega)\,\ket{S\,m_S},
\end{equation}
where $\ket{S\,m_S}$ are the states of total spin $S$ of the pair, and, for each spin component, the hemisphere integrals acquire a direct meaning:
\begin{equation}
A_\f+A_\bk=\int d\Omega\,\mathcal M,\qquad A_\f-A_\bk=\int d\Omega\,\operatorname{sgn}(\hat n\cdot\hat p)\,\mathcal M .
\label{eq:partial_waves}
\end{equation}
The sum projects onto the $S$ wave, $L=0$. The function $\operatorname{sgn}(\hat n\cdot\hat p)$ is odd under
$\vec p\to-\vec p$, so that the difference receives contributions only from odd $L$. A $\ket{\Psi^-}_p$ component of the momentum
state therefore requires odd-$L$ waves, and parity and angular momentum determine the results in the canonical basis. The
$1^{--}$ pairs of the $q\bar q$ channel and the $0^{++}$ pairs of the Higgs boson decay give $\ket{\Psi^+}_p$ for any axis, while
$gg\to t\bar t$ also produces odd-$L$ waves. In the helicity basis, instead, the results are fixed by the azimuthal modes of the
helicity amplitudes.
In the canonical basis, the probabilities of the two projections, summed over the spins and colors, and their interference are
\begin{equation}
\begin{gathered}
P_S=\frac{1}{\mathcal I}\sum_k|A^{(k)}_\f+A^{(k)}_\bk|^2,\qquad
P_{\rm sgn}=\frac{1}{\mathcal I}\sum_k|A^{(k)}_\f-A^{(k)}_\bk|^2,\\
X=\frac{1}{\mathcal I}\sum_k(A^{(k)}_\f+A^{(k)}_\bk)(A^{(k)}_\f-A^{(k)}_\bk)^*,
\end{gathered}
\label{eq:PS_Psgn}
\end{equation}
with $\mathcal I=4\pi\sum_k\int d\Omega\,|\mathcal M^{(k)}|^2$, where $P_S$ is the probability of the $S$ wave and $P_{\rm sgn}$ that of the odd wave $\operatorname{sgn}(\hat n\cdot\hat p)$, both
normalized as $\int d\Omega\,|Y_{00}|^2=1$. Their sum is the weight of \eq{eq:w_gen}, $w=P_S+P_{\rm sgn}$, and the off-diagonal
element of the momentum state, $\kappa_p=2\rho_{\f\bk,\bk\f}$, is
\begin{equation}
\kappa_p=\frac{P_S-P_{\rm sgn}-2i\,\Im X}{P_S+P_{\rm sgn}} .
\label{eq:kappa_PS}
\end{equation}
What is off-diagonal in the directions is diagonal in the partial waves, up to the interference term. The reflection through the plane normal to $\hat n$, which exchanges the two hemispheres, is a symmetry of all the processes considered here, with unpolarized partons, so that $X=0$, the two diagonal elements are equal and $\kappa_p=(P_S-P_{\rm sgn})/(P_S+P_{\rm sgn})$ is real. Conservation laws, which state which partial waves are populated, can
therefore fix the momentum coherence (Sec.~\ref{sec:measurable}).

We characterize the joint state with its purity, and we quantify the entanglement with the concurrence $\mathcal C_p$ of the momentum state $\operatorname{tr}_s\rho$, the
concurrence $\mathcal C_s$ (for qubits) or the negativity $\mathcal N_s$ (for qutrits) of the spin state
$\operatorname{tr}_p\rho$, and the negativities $\mathcal N(1|2)$ between the two particles and $\mathcal N(p|s)$ between momenta
and spins. The negativity of a state with respect to a bipartition is $\mathcal N=(\|\rho^\Gamma\|_1-1)/2$, where $\rho^\Gamma$
is the partial transpose of the state with respect to one of the two parts and $\|\cdot\|_1$ is the trace
norm~\cite{Vidal:2002zz}. It vanishes for separable states and reaches $(d-1)/2$ for a maximally entangled state of two systems of dimension $d$. The converse holds only for pure states and for systems of dimension $2\times2$ and $2\times3$~\cite{Horodecki:1996nc}. In higher dimensions a non-vanishing negativity implies entanglement, whereas a vanishing one does not exclude it. Where we state below that a mixed state is not entangled, we therefore show that it is separable. Each particle carries a hemisphere qubit and a spin, so that its dimension is $d=2\times2=4$ for a top quark and $d=2\times3=6$ for a $Z$ boson, and the maximal value of $\mathcal N(1|2)$ is therefore $3/2$ for $t\bar t$ and $5/2$ for $ZZ$. In all the cases below the momentum
and the spin of the same particle are not entangled with each other: the state of $(h_1,s_1)$ is separable.
Momentum conservation restricts the two hemisphere qubits to the combinations $\ket{\f;\bk}$ and $\ket{\bk;\f}$. In the separation $p|s$ of the momenta from the spins, both hemisphere qubits lie on the same side and act as a single qubit, so that the bipartition is of the $2\times4$ type for $t\bar t$ and $2\times9$ for $ZZ$, and $\mathcal N(p|s)\le1/2$. In the separation $1|2$ of the two particles they lie on opposite sides, and each particle keeps its full dimension (paper~I).

\subsection{$H\to ZZ^*$}

\paragraph{Helicity basis.}
Only the longitudinal amplitude survives the projection, so that the joint state is
\begin{equation}
\rho=\ket{\Psi^+}\!\bra{\Psi^+}_p\otimes\ket{0,0}\!\bra{0,0},
\end{equation}
for any axis and any masses. This is a pure product state of momenta and spins, in which the helicities of the two $Z$ bosons are
not entangled, $\mathcal N_s=0$, and the negativity between the two bosons, $\mathcal N(Z_1|Z_2)=1/2$, is due to the momenta alone.
This result depends on the phases of the helicity states. If these are defined through the rotation $R(\phi,\theta,0)$, all the
amplitudes of \eq{eq:hzz_amps} are isotropic, with $\mathcal M_{\pm\pm}=-g\,m_Z/c_W$, the weight is $w=1$, and the momentum state
$\ket{\Psi^+}_p$ comes with the entangled spin state
\begin{equation}
\ket{\zeta_\gamma}=\frac{-\ket{-1,-1}+\gamma\ket{0,0}-\ket{+1,+1}}{\sqrt{2+\gamma^2}},\qquad
\mathcal N_s=\frac{1+2\gamma}{2+\gamma^2},\qquad \mathcal N(Z_1|Z_2)=\frac{1+4\mathcal N_s}{2}.
\end{equation}
In that convention $(m_1,m_2)=(m_Z,30\text{ GeV})$ gives $\gamma=1.17$, $\mathcal N_s=0.99$ and $\mathcal N(Z_1|Z_2)=2.48$, and the
incoherent average over the Breit--Wigner distributions, with $m_{1,2}>12$~GeV, gives a mixed spin state with $\mathcal N_s=0.73$
and $\mathcal N(Z_1|Z_2)=1.95$.
\paragraph{Canonical basis.}
A $0^{++}$ state of two vector bosons has $(L,S)=(0,0)$ or $(2,2)$, and only $L=0$ survives in \eq{eq:partial_waves}. Hence
\begin{equation}
\rho^{\rm can}=\ket{\Psi^+}\!\bra{\Psi^+}_p\otimes\ket{S{=}0}\!\bra{S{=}0},\qquad
\ket{S{=}0}=\frac{\ket{+1,-1}-\ket{0,0}+\ket{-1,+1}}{\sqrt3},
\end{equation}
for any axis and any masses, which we confirmed numerically. The two $Z$ bosons are maximally entangled, with $\mathcal N_s=1$ and
$\mathcal N(Z_1|Z_2)=5/2$, and the Breit--Wigner average does not change the state. The momentum state of $H\to ZZ^*$ is thus
$\ket{\Psi^+}$ in both bases, but it comes with different spin states.

With the spins quantized along a fixed axis, Ref.~\cite{Aguilar-Saavedra:2025njw} finds instead that momenta and spins are
entangled in this decay. The two results are consistent: that entanglement comes from the superposition of the $(L,S)=(0,0)$ and
$(2,2)$ components, which the finer partition described in Sec.~\ref{sec:hzz} resolves and the hemisphere states discard.

\subsection{$q\bar q\to t\bar t$}

The amplitudes are those of $e^+e^-\to\tau^+\tau^-$ with $m_\tau\to m_t$, and the color factors cancel in the normalized state.

\paragraph{Helicity basis, $y$ hemispheres.}
The two helicity configurations of the initial state give the pure states
\begin{align}
\ket{\psi_{-+}}&=-8\,\ket{\Psi^-}_p\ket{\Psi^-}_s-i\,\pi^2\sqrt{(1-\beta^2)/2}\,\ket{\Psi^+}_p\ket{--},\nonumber\\
\ket{\psi_{+-}}&=-8\,\ket{\Psi^-}_p\ket{\Psi^-}_s+i\,\pi^2\sqrt{(1-\beta^2)/2}\,\ket{\Psi^+}_p\ket{++},
\end{align}
with $\ket{\Psi^\pm}_s=(\ket{-+}\pm\ket{+-})/\sqrt2$. The helicity-conserving amplitudes give
$\ket{\Psi^-}_p\ket{\Psi^-}_s$ and the helicity-flip amplitudes give $\ket{\Psi^+}_p$ with equal helicities, in coherent
superposition. The mixed state $\rho=\frac12\sum\ket{\hat\psi}\!\bra{\hat\psi}$ of the two normalized components has eigenvalues
$\frac12(1\pm128/N)$, with $N=128+\pi^4(1-\beta^2)$, and reduced states
\begin{align}
\rho_p&=\frac{128\,\ket{\Psi^-}\!\bra{\Psi^-}_p+\pi^4(1-\beta^2)\,\ket{\Psi^+}\!\bra{\Psi^+}_p}{N},\nonumber\\
\rho_s&=\frac{128\,\ket{\Psi^-}\!\bra{\Psi^-}_s+\frac{\pi^4(1-\beta^2)}{2}\big(\ket{--}\!\bra{--}+\ket{++}\!\bra{++}\big)}{N},
\end{align}
both with concurrence $(128-\pi^4(1-\beta^2))/N$. As $\shat\to\infty$ the state tends to $\ket{\Psi^-}_p\ket{\Psi^-}_s$, which carries two
ebits between the $t$ and the $\bar t$, one ebit being the entanglement of a Bell state. For $\beta<1$ the coherence between the two terms entangles the momenta with the spins. This is
the only case in which that happens. Since the momentum part lives in the two-dimensional space spanned by $\ket{\f;\bk}$ and
$\ket{\bk;\f}$, each pure component has Schmidt rank two between momenta and spins, and its concurrence is
\begin{equation}
\mathcal C(p|s)=\frac{2\cdot8\cdot\pi^2\sqrt{(1-\beta^2)/2}}{64+\pi^4(1-\beta^2)/2}=\frac{16\sqrt2\,\pi^2\sqrt{1-\beta^2}}{128+\pi^4(1-\beta^2)},
\label{eq:Cps}
\end{equation}
which decreases monotonically as $\beta$, and therefore $m_{t\bar t}$, grows. It equals $0.99$, $0.96$, $0.88$, $0.55$ and $0.29$ at $m_{t\bar t}=350$, $400$,
$500$, $1000$ and $2000$~GeV. The physical state is the equal mixture of the two
components, whose mass terms point to the orthogonal spin states $\ket{--}$ and $\ket{++}$, so that its momentum--spin entanglement
is smaller than \eq{eq:Cps}. Since the spins span a three-dimensional space, the concurrence of the mixed state has no closed form
and we use the negativity: $\mathcal N(p|s)=0.35$, $0.34$, $0.31$, $0.20$ and $0.10$ at the same masses, the maximum for a qubit
being $1/2$.
\paragraph{Helicity basis, $z$ hemispheres.}
Only the helicity-flip terms survive, and the state is
\begin{equation}
\rho=\ket{\Psi^+}\!\bra{\Psi^+}_p\otimes\frac12\big(\ket{--}\!\bra{--}+\ket{++}\!\bra{++}\big).
\end{equation}
\paragraph{Canonical basis.}
A $1^{--}$ pair has $S=1$ and $L=0,2$, so that only the $S$ wave survives, and it carries $m_S=J_z=\pm1$:
\begin{equation}
\rho^{\rm can}_{q\bar q}=\ket{\Psi^+}\!\bra{\Psi^+}_p\otimes\frac12\big(\ket{\uparrow\uparrow}\!\bra{\uparrow\uparrow}+\ket{\downarrow\downarrow}\!\bra{\downarrow\downarrow}\big),
\end{equation}
for both axes and all energies.

\subsection{$gg\to t\bar t$}

\paragraph{Helicity basis, $y$ hemispheres.}
Every $gg$ amplitude carries a single azimuthal mode with $\nu\neq0$ (Table~\ref{tab:gg}). Hence all the surviving terms share the
momentum factor $\ket{\Psi^-}_p$ and the state factorizes, $\rho=\ket{\Psi^-}\!\bra{\Psi^-}_p\otimes\rho_s$. Only the amplitudes
with equal helicities of the top quarks survive, and from Table~\ref{tab:gg} we obtain
\begin{equation}
\rho_s=\frac12\begin{pmatrix}1&-\mathcal C_s\\ -\mathcal C_s&1\end{pmatrix}\ \text{in }\{\ket{--},\ket{++}\},\qquad
\mathcal C_s=\frac{2L^2(1-\beta^2)+\frac23\beta^2J^2}{2L^2(1+\beta^2)+\frac{10}{9}\beta^2J^2}.
\end{equation}
The spin concurrence goes from $1$ at threshold to $0.33$ at $m_{t\bar t}=500$~GeV and $0.04$ at $2$~TeV.
\paragraph{Helicity basis, $z$ hemispheres.} The projection onto the hemisphere states vanishes, as for the momentum state.
\paragraph{Canonical basis.}
In this case the state must be computed numerically. It is not a product of momentum and spin, but it is separable. Its partial
transpose across the bipartition between momenta and spins is positive. For the $y$ hemispheres the state has rank four, equal to
the dimension of the spin space, and for the $z$ hemispheres the spins span only three dimensions. In both cases a positive
partial transpose implies separability~\cite{Horodecki:1996nc,Kraus:1999mhv}. Near threshold $gg\to t\bar t$ is dominated by the $^1S_0$ wave, in the notation $^{2S+1}L_J$,
and the state approaches $\ket{\Psi^+}_p\otimes\ket{\text{singlet}}_s$: at $m_{t\bar t}=346$~GeV the fidelity of the spin state
with the singlet, $\bra{\text{singlet}}\operatorname{tr}_p\rho\ket{\text{singlet}}$, is $0.996$
($y$) and $0.999$ ($z$), and $\mathcal N(t|\bar t)=1.49$. As $m_{t\bar t}$ grows, the odd-$L$ waves $^3P_0$ and $^3P_2$, with
$J^{PC}=0^{++}$ and $2^{++}$, enter. For the $y$ hemispheres the momentum coherence changes sign, from $\kappa_p=+0.09$ at
$700$~GeV to $-0.52$ at $2$~TeV, while the spin state becomes mostly triplet and the spin entanglement vanishes. For the $z$
hemispheres $\kappa_p$ stays positive and decreases.

\subsection{$pp\to t\bar t$}
\label{sec:joint_pp}

\begin{figure}[t]
\centering
\includegraphics[width=0.62\linewidth]{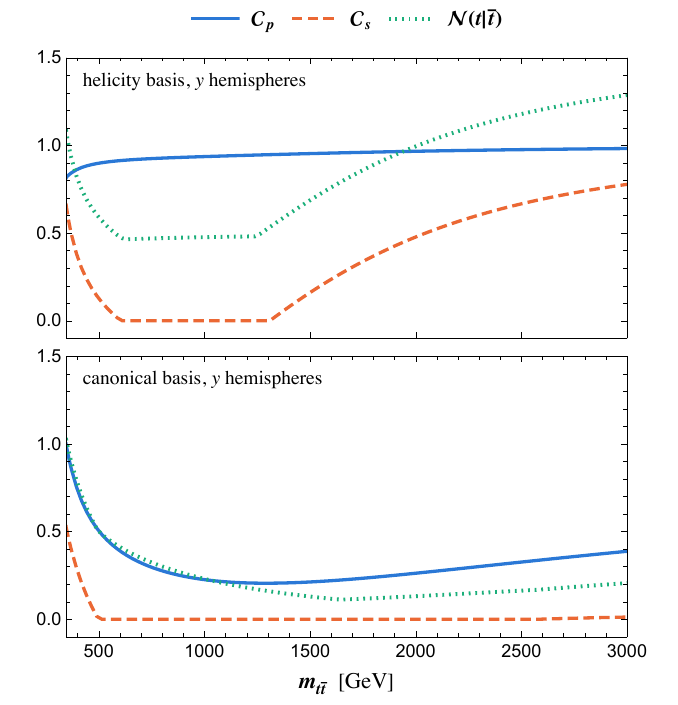}
\caption{Momentum concurrence $\mathcal C_p$ (solid), spin concurrence $\mathcal C_s$ (dashed) and negativity between the $t$ and
the $\bar t$ (dotted) of the joint state of momenta and spins of $pp\to t\bar t$ at fixed $m_{t\bar t}$, for the $y$ hemispheres,
in the helicity basis (top) and in the canonical basis (bottom), with the PDF4LHC21 luminosities and $m_t=172.5$~GeV.}
\label{fig:joint}
\end{figure}

The joint state of momenta and spins of $pp\to t\bar t$ follows from the two partonic channels as in
\eq{eq:rho_pp}, with the unnormalized joint matrices $G_{gg}(\shat)$ and $G_{q\bar q}(\shat)$ normalized like
$d\hat\sigma/d\Omega$:
\begin{equation}
\rho_{pp}\propto\int d\shat\left[\frac{d\mathcal L_{gg}}{d\shat}\,G_{gg}(\shat)+\frac{d\mathcal L_{q\bar q}}{d\shat}\,G_{q\bar q}(\shat)\right].
\label{eq:rho_pp_joint}
\end{equation}
The hadronic state is thus an incoherent mixture of the partonic states of the two channels at all partonic energies, and it is mixed even where these are pure. For this state $\mathcal C_p$ and $\mathcal C_s$ are concurrences of two-qubit states, which vanish if and only if the state is separable, while $\mathcal N(t|\bar t)$ and $\mathcal N(p|s)$ refer to bipartitions of dimension $4\times4$ and $2\times4$ and are sufficient conditions for entanglement.
We compute $G_{gg}$ and $G_{q\bar q}$ on a grid of 40 values of $m_{t\bar t}$ between threshold and $5$~TeV, interpolate them with
a relative accuracy better than $3\times10^{-5}$, and integrate with the PDF4LHC21 luminosities as in Sec.~\ref{sec:ttbar}. The
trace over the spins reproduces the momentum states of Table~\ref{tab:lhc}. For the $z$ hemispheres in the helicity basis only the
$q\bar q$ channel contributes, and the state is
$\ket{\Psi^+}\!\bra{\Psi^+}_p\otimes\frac12(\ket{--}\!\bra{--}+\ket{++}\!\bra{++})$ for any parton distributions.
Table~\ref{tab:pp_joint} gives the results for the other three cases, and Fig.~\ref{fig:joint} shows them at fixed $m_{t\bar t}$.

\paragraph{Helicity basis, $y$ hemispheres.}
Keeping the spins does not change the momentum state, which has $\mathcal C_p=0.881$ inclusively. The spin state is a mixture of
the $gg$ spin state, which is correlated in $\{\ket{--},\ket{++}\}$, and of the $q\bar q$ spin state, which is dominated by
$\ket{\Psi^-}_s$. The two compete. Near threshold the $gg$ spin state is close to maximally entangled. At intermediate masses the
two contributions cancel, and $\mathcal C_s=0$ between about $600$~GeV and $1.3$~TeV. At high masses the $q\bar q$ spin state takes
over, with $\mathcal C_s=0.75$ above $2.5$~TeV. The negativity between the $t$ and the $\bar t$ follows the same pattern, with a
minimum of about $0.47$ that is due to the momenta alone. The negativity between momenta and spins is small,
$\mathcal N(p|s)\le0.04$, and arises from the $q\bar q$ channel, since the $gg$ states are products.
\paragraph{Canonical basis.}
Both channels give $\kappa_p>0$ near threshold, where the $gg$ channel is dominated by the $^1S_0$ wave and the $q\bar q$ channel
is a pure $S$ wave. The state then approaches $\ket{\Psi^+}_p$, with $\mathcal C_p=0.84$ ($y$) and $0.88$ ($z$) in the first bin.
At higher masses the odd-$L$ waves of the $gg$ channel reduce the momentum coherence, and for the $y$ hemispheres they reverse its
sign in that channel. The $q\bar q$ channel, which keeps $\ket{\Psi^+}_p$, restores the coherence at the highest masses. The spin
entanglement is confined to the threshold region, where it comes from the $gg$ singlet, and momenta and spins are not entangled at
any mass, since the state is a mixture of the separable states of the two channels. Inclusively, $\mathcal C_p=0.61$ ($y$) and $0.70$ ($z$), to be compared with $0.88$ in the helicity
basis.

\begin{table}[t]
\centering
\footnotesize
\setlength{\tabcolsep}{3pt}
\begin{tabular}{@{}r|ccccc|cccc|cccc@{}}
\toprule
& \multicolumn{5}{c|}{helicity, $y$} & \multicolumn{4}{c|}{canonical, $y$} & \multicolumn{4}{c}{canonical, $z$}\\
$m_{t\bar t}$ [GeV] & $\operatorname{tr}\rho^2$ & $\kappa_p$ & $\mathcal C_s$ & $\mathcal N(t|\bar t)$ & $\mathcal N(p|s)$
 & $\operatorname{tr}\rho^2$ & $\kappa_p$ & $\mathcal C_s$ & $\mathcal N(t|\bar t)$
 & $\operatorname{tr}\rho^2$ & $\kappa_p$ & $\mathcal C_s$ & $\mathcal N(t|\bar t)$\\
\midrule
inclusive   & 0.420 & $-0.881$ & 0.236 & 0.690 & 0.007 & 0.350 & $+0.608$ & 0.098 & 0.598 & 0.379 & $+0.699$ & 0.330 & 0.661\\
345--400    & 0.527 & $-0.846$ & 0.477 & 0.913 & 0.006 & 0.504 & $+0.841$ & 0.378 & 0.878 & 0.522 & $+0.875$ & 0.474 & 0.904\\
400--500    & 0.425 & $-0.882$ & 0.243 & 0.697 & 0.006 & 0.369 & $+0.619$ & 0.138 & 0.638 & 0.394 & $+0.694$ & 0.364 & 0.691\\
500--600    & 0.376 & $-0.905$ & 0.070 & 0.538 & 0.007 & 0.279 & $+0.450$ & 0     & 0.458 & 0.301 & $+0.563$ & 0.234 & 0.488\\
600--800    & 0.347 & $-0.919$ & 0     & 0.466 & 0.009 & 0.227 & $+0.339$ & 0     & 0.365 & 0.243 & $+0.501$ & 0.099 & 0.319\\
800--1000   & 0.326 & $-0.931$ & 0     & 0.473 & 0.013 & 0.195 & $+0.253$ & 0     & 0.271 & 0.204 & $+0.492$ & 0     & 0.246\\
1000--1500  & 0.343 & $-0.942$ & 0     & 0.479 & 0.019 & 0.185 & $+0.214$ & 0     & 0.193 & 0.194 & $+0.542$ & 0     & 0.271\\
1500--2500  & 0.501 & $-0.960$ & 0.322 & 0.843 & 0.033 & 0.200 & $+0.236$ & 0     & 0.118 & 0.242 & $+0.684$ & 0     & 0.342\\
$>2500$     & 0.777 & $-0.980$ & 0.746 & 1.255 & 0.042 & 0.248 & $+0.371$ & 0.007 & 0.193 & 0.363 & $+0.857$ & 0     & 0.429\\
\bottomrule
\end{tabular}
\caption{Joint state of momenta and spins of $pp\to t\bar t$ with the PDF4LHC21 luminosities, inclusively and in bins of
$m_{t\bar t}$, in the helicity basis for the $y$ hemispheres and in the canonical basis for the $y$ and the $z$ hemispheres. The
columns give the purity, the off-diagonal element $\kappa_p$ of the momentum state, so that $\mathcal C_p=|\kappa_p|$, the spin
concurrence $\mathcal C_s$, and the negativities between the $t$ and the $\bar t$ and between momenta and spins. In the canonical
basis $\mathcal N(p|s)=0$ in all bins. The maximal value of $\mathcal N(t|\bar t)$ is $3/2$.}
\label{tab:pp_joint}
\end{table}

\section{Final states with jets}
\label{sec:jets}

The partonic CM frame is reconstructed from the two final-state objects: the scattering angle $\theta^*$ in that frame follows from the difference $\Delta y$ between their
rapidities, $\cos\theta^*=\tanh(\Delta y/2)$, which is invariant under boosts along the beam, and $\phi$ is their common azimuth. The
amplitudes are those of massless partons, and we trace over helicities and colors as before. Three features are new:

\paragraph{Distinguishability.} The two qubits must refer to distinguishable objects, and two untagged jets are not. Labeling them
by their transverse momentum is empty at leading order, where the two are equal, and labeling them by rapidity fixes the hemisphere
of each, which leaves nothing to be entangled. We therefore consider three final states in which the two objects carry different
labels. The first is $b\bar b$ with flavor and charge tagging, from $gg\to b\bar b$ and $q\bar q\to b\bar b$ with $q=u,d,s$, where
particle 1 is the $\bar b$ as for $t\bar t$. The second is $\gamma+$jet, from $q\bar q\to g\gamma$, $qg\to q\gamma$ and
$\bar qg\to\bar q\gamma$, where particle 1 is the photon. The third is a quark jet with a gluon jet, from $qg\to qg$ and
$\bar qg\to\bar qg$ with an ideal quark--gluon tag, where particle 1 is the gluon. In the last two cases the initial state is not
symmetric, and both orientations (the quark from the proton that moves along $+\hat z$ or along $-\hat z$) contribute with equal
weight in $pp$ collisions.
\paragraph{Acceptance.} The $t$- and $u$-channel poles make the hemisphere integrals of the gluon-exchange amplitudes diverge in
the forward direction, and the total rates diverge faster. We therefore restrict the scattering angle to $|\cos\theta^*|<c_{\max}$, as in
the experimental analyses. The measurements of dijet angular distributions require $\chi_{\rm dijet}=e^{|\Delta y|}<16$, that is
$c_{\max}=15/17$~\cite{CMS:2018ucw}, and the searches for dijet resonances require $|\Delta y|<1.3$~\cite{CMS:2019gwf}, that is $c_{\max}=\tanh0.65=0.572$. The
hemisphere states of \eq{eq:chi_h} are then restricted to the intersection of each hemisphere with the
acceptance, of area $2\pi c_{\max}$ for both axes, and the weight of \eq{eq:w_gen} becomes
\begin{equation}
w=\frac{1}{2\pi c_{\max}}\,\frac{\sum_k\big(|A^{(k)}_{\f}|^2+|A^{(k)}_{\bk}|^2\big)}{\sum_k\int_{|\cos\theta|<c_{\max}}d\Omega\,|\mathcal M^{(k)}|^2} .
\label{eq:w_def}
\end{equation}
\paragraph{Spin.} The partons are massless and their spin is not measured. The helicity basis is then the only one available: no
rest frame exists in which to define a canonical basis, and the comparison of Sec.~\ref{sec:joint} cannot
be made.

\subsection{Azimuthal selection rule}

With the initial partons along $\pm\hat z$ and the helicity states of each final particle defined by the rotation
$R(\phi_p,\theta_p,-\phi_p)$, invariance under rotations about the beam gives
\begin{equation}
\mathcal M^{(k)}(\theta,\phi)=e^{i\nu_k\phi}\,\mathcal M^{(k)}(\theta,0),\qquad \nu_k=(\lambda_a-\lambda_b)-(\lambda_1+\lambda_2),
\label{eq:nk}
\end{equation}
where $\lambda_{a,b}$ are the helicities of the partons that move along $\pm\hat z$ and $\lambda_{1,2}$ those of the final
particles. With the azimuthal integrals of Sec.~\ref{sec:method}, every amplitude with odd $\nu_k$ contributes $\ket{\Psi^-}$ to the
state of the $y$ hemispheres, $\nu_k=0$ contributes $\ket{\Psi^+}$, and even $\nu_k\neq0$ contributes nothing. For the $z$ axis only
$\nu_k=0$ contributes. For massless partons helicity conservation fixes $\nu_k$ in each channel, as shown in
Table~\ref{tab:jets_modes}. No amplitude has $\nu_k=0$:
for the $z$ hemispheres the projection annihilates the state in every channel, $w=0$. For the $y$ hemispheres, instead, every
channel that survives gives $\ket{\Psi^-}$, with $\mathcal C=1$ and $\mathfrak m_{12}=2$, for any acceptance. The process
$gg\to b\bar b$ has only $\nu=\pm2$ and does not contribute, in agreement with $f_{gg}\propto m_t^2/\shat$ found for
$gg\to t\bar t$. Lastly, for the $qg$ channels, only the orientation with the gluon along $+\hat z$ contributes, as all the modes
have $\nu=\pm2$ when the quark moves along $+\hat z$.

Since every contribution is the same pure state, the hadronic state is $\ket{\Psi^-}$ for all three final states, independently of
the parton distributions and of the invariant mass. Only the weight depends on them. The entanglement and the nonlocality of the
state are maximal,
\begin{equation}
\operatorname{tr}\rho^2=1,\qquad\mathcal C=1,\qquad\mathfrak m_{12}=2,
\label{eq:jets_qit}
\end{equation}
so that the CHSH operator reaches the Tsirelson bound $2\sqrt{\mathfrak m_{12}}=2\sqrt2$~\cite{Horodecki:1995nsk}, as for
$gg\to t\bar t$.

\begin{table}[t]
\centering
\setlength{\tabcolsep}{8pt}\renewcommand{\arraystretch}{1.25}
\begin{tabular}{llcccc}
\toprule
channel & modes $\nu_k$ & $y$ state & $w$ ($c_{\max}=0.572$) & $w$ ($c_{\max}=15/17$) & $w$ ($c_{\max}\to0$)\\[2pt]
\midrule
$gg\to b\bar b$          & $\pm2$ & --- & 0 & 0 & 0\\
$q\bar q\to b\bar b$     & $\pm1$ & $\ket{\Psi^-}$ & 0.365 & 0.322 & $4/\pi^2$\\
$q\bar q\to g\gamma$     & $\pm1$ & $\ket{\Psi^-}$ & 0.360 & 0.284 & $4/\pi^2$\\
$qg\to q\gamma$          & $\pm2$\,/\,$\pm1$ & $\ket{\Psi^-}$ & 0.196 & 0.177 & $2/\pi^2$\\
$qg\to qg$               & $\pm2$\,/\,$\pm1$ & $\ket{\Psi^-}$ & 0.173 & 0.105 & $2/\pi^2$\\
\bottomrule
\end{tabular}
\caption{Azimuthal modes $\nu_k$ of the helicity amplitudes, coarse-grained state for the $y$ hemispheres and weight $w$ of
\eq{eq:w_def} for the partonic channels with massless partons, for three values of the acceptance $|\cos\theta^*|<c_{\max}$. The
antiquark channels give the same results. For the $z$ hemispheres $w=0$ in all channels. For the $qg$ channels the modes are given
for the quark and for the gluon along $+\hat z$, and the weights include both orientations.}
\label{tab:jets_modes}
\end{table}

\begin{figure}[t]
\centering
\includegraphics[width=0.85\linewidth]{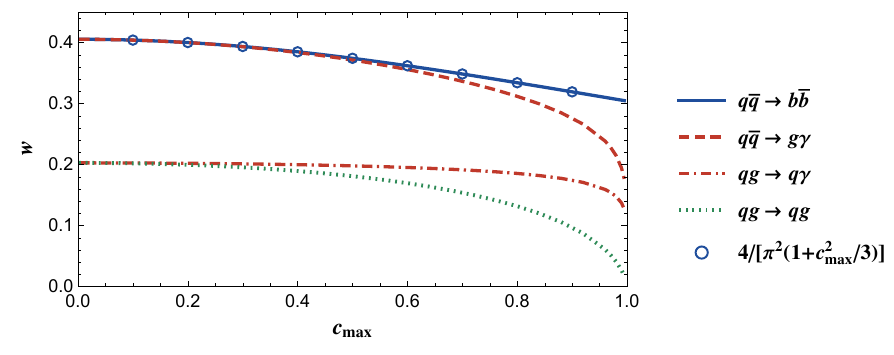}
\caption{Weight $w$ of the $\ket{\Psi^-}$ state kept by the $y$ hemispheres as a function of the acceptance $|\cos\theta^*|<c_{\max}$,
for the partonic channels with massless partons. The open circles are the closed form for $q\bar q\to b\bar b$.}
\label{fig:jets_w}
\end{figure}

The weights of the $q\bar q$ channels can be computed considering that the helicity amplitudes are proportional to $1\pm\cos\theta$, for
$q\bar q\to b\bar b$, and to $\sqrt{(1\pm\cos\theta)/(1\mp\cos\theta)}$ for $q\bar q\to g\gamma$. Consequently, \eq{eq:w_def} gives
\begin{equation}
w_{q\bar q\to b\bar b}=\frac{4}{\pi^2\,(1+c_{\max}^2/3)},\qquad
w_{q\bar q\to g\gamma}=\frac{8\arcsin^2c_{\max}}{\pi^2\,c_{\max}\,(4\,\mathrm{artanh}\,c_{\max}-2c_{\max})} .
\end{equation}
For $qg\to q\gamma$ with the gluon along $+\hat z$, the amplitudes with $\nu=\pm1$ are $2\sqrt2/\sqrt{1+\cos\theta}$ and
$\sqrt2\sqrt{1+\cos\theta}$, while those with $\nu=\pm2$ for the other orientation are the same functions of $-\cos\theta$, so that
\begin{equation}
w_{qg\to q\gamma}=\frac{32\big(\sqrt{1+c_{\max}}-\sqrt{1-c_{\max}}\big)^2+\frac89\big[(1+c_{\max})^{3/2}-(1-c_{\max})^{3/2}\big]^2}{\pi^2\,c_{\max}\,\big(8\ln\frac{1+c_{\max}}{1-c_{\max}}+4c_{\max}\big)} .
\end{equation}
Figure~\ref{fig:jets_w} shows the weights. They decrease as the acceptance grows toward the forward peaks, which are carried partly
by modes that the projection removes.

\subsection{Hadronic weights}

The state does not depend on the parton distributions, but the weight does, through the fraction of the rate that comes from the
channels with vanishing contributions. We combine the channels as in \eq{eq:rho_pp}, with the PDF4LHC21 luminosities at
$\sqrt S=14$~TeV and $\mu=\sqrt{\shat}$: $gg$ and $q\bar q$ as in Sec.~\ref{sec:ttbar}, weighted by the square of the quark charge $e_q$ for
$\gamma+$jet, and $qg$ with $q=u,d,s,c,b$. Since the partonic states do not depend on
$\shat$ for massless partons, each channel enters only through the integral of $\shat^{-1}\,d\mathcal L/d\shat$ over the mass bin.
Table~\ref{tab:jets_pp} gives the results for $c_{\max}=0.572$.

\begin{table}[t]
\centering
\setlength{\tabcolsep}{8pt}\renewcommand{\arraystretch}{1.25}
\begin{tabular}{lccccc}
\toprule
 & inclusive & 100--200 & 200--500 & 500--1000 & 1000--3000\\[2pt]
\midrule
$b\bar b$: $w$                  & 0.021 & 0.020 & 0.031 & 0.060 & 0.111\\
\quad $gg$ fraction             & 0.94 & 0.95 & 0.92 & 0.84 & 0.70\\
$\gamma+$jet: $w$               & 0.209 & 0.208 & 0.211 & 0.217 & 0.223\\
\quad $qg+\bar qg$ fraction     & 0.92 & 0.92 & 0.91 & 0.87 & 0.83\\
$q+g$ jets: $w$                 & 0.173 & 0.173 & 0.173 & 0.173 & 0.173\\
\bottomrule
\end{tabular}
\caption{Weight $w$ of the $\ket{\Psi^-}$ state for the $y$ hemispheres in $pp$ collisions, for $|\cos\theta^*|<0.572$,
inclusively ($100$~GeV$<M<3$~TeV) and in bins of the invariant mass $M$ of the pair (in GeV), together with the fraction of the
accepted cross section that comes from the dominant channel. The coarse-grained state is $\ket{\Psi^-}$, with $\mathcal C=1$ and
$\mathfrak m_{12}=2$, in every bin.}
\label{tab:jets_pp}
\end{table}

For $b\bar b$ the weight is small because $gg\to b\bar b$, which dominates the rate, does not contribute, and it grows with $M$
together with the $q\bar q$ fraction. For $\gamma+$jet the weight is dominated by the $qg$ channels. For a quark jet with a gluon
jet it is the partonic weight, since $qg\to qg$ and $\bar qg\to\bar qg$ give the same value.

\paragraph{Mass of the $b$ quark.} With $m_b=4.8$~GeV the helicity-flip amplitudes of $q\bar q\to b\bar b$ give a $\ket{\Psi^+}$
admixture, as for $\tau$ pairs and top quarks, and $gg\to b\bar b$ contributes a $\ket{\Psi^-}$ component with a weight of order
$m_b^2/\shat$. At fixed $m_{b\bar b}$ and for $c_{\max}=0.572$ the hadronic state of the $y$ hemispheres has $\kappa=-0.986$, $-0.995$
and $-0.999$ at $100$, $200$ and $500$~GeV. The massless results are thus the high-energy limit of those for $t\bar t$, where
$\kappa\to-1$ above $2.5$~TeV (Table~\ref{tab:pp_joint}).
\paragraph{Pseudo-spin operators.} With the pseudo-spin operators of Sec.~\ref{sec:pseudospin}, restricted to the acceptance, the
two orientations of the $qg$ channels cancel in \eq{eq:kappa_ps}, and the momentum state of $\gamma+$jet receives a coherence only
from $q\bar q\to g\gamma$, while that of a quark jet with a gluon jet is the classical mixture, $\kappa=0$. For $c_{\max}=0.572$ the
partonic values are $\kappa=-0.80$ for $q\bar q\to b\bar b$, where $\kappa=-(1-c_{\max}^2/3)/(1+c_{\max}^2/3)$, $\kappa=+0.58$ for
$gg\to b\bar b$ and $\kappa=-0.78$ for $q\bar q\to g\gamma$. The hadronic states in the mass range of Table~\ref{tab:jets_pp} have
$\kappa=+0.50$ for $b\bar b$ and $\kappa=-0.06$ for $\gamma+$jet.

\subsection{Dependence on the phase convention}

For massive particles we assessed the dependence of the coarse-grained state on the spin basis by comparing the helicity basis
with the canonical one. For massless partons this is not possible, and the dependence is stronger. The helicity states of a
massless particle of helicity $\lambda$, as functions of its direction, cannot be given phases that are continuous over the whole
sphere, so that every convention has a singular
direction. With $R(\phi,\theta,-\phi)$ this direction is $\theta=\pi$, and particle 2 reaches it when particle 1 moves along
$+\hat z$. Since the hemisphere integrals in \eq{eq:rho_def} combine amplitudes at different directions, the coarse-grained state
depends on where the singular direction is placed.

This yields two consequences: firstly, the two orientations of the $qg$ channels are related by a rotation by $\pi$ about
an axis transverse to the beam, which maps the $y$ hemispheres into each other. A covariant procedure would assign them the same
state. Instead, one orientation gives $\ket{\Psi^-}$ and the other gives nothing (Table~\ref{tab:jets_modes}). Second, the standard
two-particle convention of Jacob and Wick~\cite{Jacob:1959at}, in which the state of particle 2 is obtained by applying
$R(\phi,\theta,-\phi)$ to a particle that moves along $-\hat z$, differs from ours by a phase $e^{-2i\lambda_2\phi}$, so that
$\nu_k$ is replaced by $(\lambda_a-\lambda_b)-(\lambda_1-\lambda_2)$. For a fermion as particle 2 this changes the parity of every
$\nu_k$. In that convention $q\bar q\to b\bar b$ gives $\ket{\Psi^+}$, $gg\to b\bar b$ gives $\ket{\Psi^-}$, and the $z$ hemispheres
no longer annihilate the state in the $q\bar q\to b\bar b$ and $qg$ channels. Table~\ref{tab:jets_jw2} gives the hadronic states.
They have the form
\begin{equation}
\rho=\begin{pmatrix}
0&0&0&0\\
0&d_{\f}&\kappa/2&0\\
0&\kappa^*/2&1-d_{\f}&0\\
0&0&0&0
\end{pmatrix},\qquad
\mathcal C=|\kappa|,\qquad\mathfrak m_{12}=1+|\kappa|^2,
\label{eq:rho_pf}
\end{equation}
which generalizes \eq{eq:rho_kappa} to a diagonal element $d_{\f}\neq\frac12$: the local Fano vectors are $\vec B^\pm=\pm(2d_{\f}-1)\hat z$, while
the correlation matrix, and with it $\mathfrak m_{12}$, is unchanged. For the $y$ hemispheres the states are mixtures of
$\ket{\Psi^-}$ and $\ket{\Psi^+}$, with $\mathcal C$ between $0.46$ and $0.73$. For $b\bar b$ the two Bell states come from
different channels, and $\mathcal C$ falls from $0.74$ at $100$--$200$~GeV to $0.06$ at $1$--$3$~TeV, where $\kappa$ changes sign.
The states of the $z$ hemispheres are close to pure but unbalanced, $d_{\f}\neq\frac12$, with $\mathcal C$ between $0.81$ and
$0.95$. All of them are entangled and have $\mathfrak m_{12}>1$.

\begin{table}[t]
\centering
\setlength{\tabcolsep}{7pt}\renewcommand{\arraystretch}{1.25}
\begin{tabular}{lccccccc}
\toprule
 & \multicolumn{3}{c}{$y$ hemispheres} & \multicolumn{4}{c}{$z$ hemispheres}\\
 & $\mathcal C$ & $\mathfrak m_{12}$ & $w$ & $d_{\f}$ & $\mathcal C$ & $\mathfrak m_{12}$ & $w$\\[2pt]
\midrule
$b\bar b$             & 0.73 & 1.53 & 0.19 & 0.76 & 0.85 & 1.72 & 0.03\\
$\gamma+$jet          & 0.46 & 1.21 & 0.61 & 0.40 & 0.95 & 1.91 & 0.46\\
$q+g$ jets            & 0.51 & 1.26 & 0.56 & 0.76 & 0.81 & 1.66 & 0.47\\
\bottomrule
\end{tabular}
\caption{Hadronic coarse-grained states of the final states with jets in the two-particle convention of Jacob and Wick, for
$|\cos\theta^*|<0.572$ and $100$~GeV$<M<3$~TeV. With the convention used in the rest of the paper the states of the $y$ hemispheres
are $\ket{\Psi^-}$, with $\mathcal C=1$ and $\mathfrak m_{12}=2$, and those of the $z$ hemispheres vanish. For the $y$ hemispheres
$\kappa<0$ for $b\bar b$ and $\kappa>0$ for the other two final states. The states of the $z$ hemispheres do not depend on the
invariant mass, and those of the $y$ hemispheres change by at most $0.05$ between $100$~GeV and $3$~TeV for $\gamma+$jet and for
$q+g$ jets.}
\label{tab:jets_jw2}
\end{table}

The coarse-grained momentum state of the final states with jets is therefore fixed by the azimuthal selection rule of
\eq{eq:nk}, together with a choice of phases for which no preferred option exists.

\section{What can be measured}
\label{sec:measurable}

As remarked in Sec.~\ref{sec:meaning}, all the observables available at a collider are diagonal in the momenta: detectors
measure, for each event, the direction of each particle and, through its decay products, the spin correlations at that momentum.
The off-diagonal elements of the coarse-grained state require, instead, the interference between amplitudes in which the same
particle goes into opposite hemispheres. Measuring them would take a momentum interferometer of the kind used with
photons~\cite{Rarity:1990zz}, which is not available for particles with GeV energies.
Keeping the spins does not change this
conclusion, but it identifies what can be measured. Grouping the events by hemisphere
configuration gives the classical--quantum state
\begin{equation}
\rho_{\rm meas}=\sum_{h}p_h\,\ket{h;\bar h}\!\bra{h;\bar h}\otimes\rho^{(h)}_s,\qquad
\rho^{(h)}_s\propto\int_h d\Omega\,\sum_k\mathcal M^{(k)}(\Omega)\,\mathcal M^{(k)\dagger}(\Omega),
\label{eq:rho_meas}
\end{equation}
where $p_h$ are the hemisphere probabilities and $\rho^{(h)}_s$ is the spin state of the events in the configuration $h$. This
state differs from the joint state of \eq{eq:joint_def} in two respects. First, the blocks that connect $\ket{\f;\bk}$ and
$\ket{\bk;\f}$, which carry all of the momentum entanglement $\mathcal C_p$ and all of the momentum--spin entanglement
$\mathcal N(p|s)$, are absent: $\rho_{\rm meas}$ has no momentum coherence by construction. Second, the diagonal blocks differ as
well. The coarse-grained block,
\begin{equation*}
A(h)A(h)^\dagger=\int_h\!\int_h d\Omega\,d\Omega'\,\mathcal M(\Omega)\mathcal M^\dagger(\Omega'),
\end{equation*}
is coherent over the directions within a hemisphere, whereas the measured one in \eq{eq:rho_meas} is an incoherent sum over the
directions. This is the spin counterpart of the difference, for the momenta, between the diagonal elements of the coarse-grained state and
the hemisphere probabilities $\operatorname{tr}[\Lambda_h\rho_p]$. The spin concurrences $\mathcal C_s$ of Sec.~\ref{sec:joint} are thus properties of the coarse-grained state, not of $\rho_{\rm meas}$.

More generally, no measurement available at a collider can witness entanglement that involves the momenta. The spins can be
measured in any basis through the decay products, but the momenta only in the hemisphere basis $\{\ket{\f;\bk},\ket{\bk;\f}\}$,
never in a superposition such as $\ket{\Psi^\pm}_p$. When one side of a bipartition is measured in a single fixed basis, all the
statistics that can be collected are reproduced by the dephased state
$D(\rho)=\sum_h\ket{h;\bar h}\!\bra{h;\bar h}\,\rho\,\ket{h;\bar h}\!\bra{h;\bar h}$, which has the classical--quantum form of
\eq{eq:rho_meas} and is separable between momenta and spins. The momentum--spin entanglement of $q\bar q\to t\bar t$, like the
momentum entanglement, lives in the coherence between the two hemisphere branches and cannot be certified, however well the spins
are reconstructed. With a single setting on the momentum side, EPR steering is excluded as well. What survives the dephasing of
the coarse-grained state is a correlation: in the helicity basis the relative sign between the $\ket{\Psi^-}_s$ and the
$\ket{\pm\pm}$ components flips between $\ket{\f;\bk}$ and $\ket{\bk;\f}$, so that the spin states of the two branches differ. A
classical mixture reproduces this difference, and it is not accessible either. The spin states of the branches are those that
accompany the uniform superposition over each hemisphere, whereas the spin state measured in a hemisphere is the $\rho^{(h)}_s$ of
\eq{eq:rho_meas}, which for unpolarized partons is the same in the two configurations, as shown in paper~I.

A direct measurement of the momentum coherence requires an interferometer for the pair. The two branches $\ket{\f;\bk}$
and $\ket{\bk;\f}$ must be recombined: mirrors redirect each particle emitted into the two opposite hemispheres onto a beam splitter,
where its paths from $\f$ and from $\bk$ overlap, and phase shifters on the paths set the measurement basis. The rates at the
outputs of the beam splitters then oscillate with the phases, with a visibility given by $|\kappa_p|$ for the states of
\eq{eq:rho_kappa}, and the correlations between the outputs on the two sides, for phases chosen independently, enter a CHSH
inequality for the momenta. This two-particle interferometer~\cite{Horne1989} has been realized
with photon pairs from parametric down-conversion, and a Bell inequality has been violated with momentum
entanglement~\cite{Rarity:1990zz}. With massive particles, mirrors and beam splitters are provided by Bragg pulses of light acting on
atoms. Pairs of metastable helium atoms with opposite momenta, emitted by a Bose--Einstein condensate in a moving optical lattice or in the collision of two condensates, have shown the two-particle interference of indistinguishable bosons at a beam splitter (the
Hong--Ou--Mandel effect~\cite{Hong:1987zz,Lopes:2015qdr}), the interference in a two-particle four-mode interferometer of the
same type~\cite{Dussarrat:2017wwi}, and, in an interferometer of the Rarity--Tapster type, correlations of the strength required to violate a Bell inequality, although not yet with independent phases on the two sides~\cite{Athreya:2025jrg}.
Superpositions of momenta of a single massive particle are observed in neutron interferometry, in which the beam splitters are perfect
silicon crystals~\cite{Rauch1974}. All these devices require a de Broglie wavelength comparable to the spacing of the diffracting
structure, optical wavelengths for atoms and interatomic distances for neutrons, while a particle with a momentum of tens of GeV
has a wavelength of order $10^{-16}$~m or less, below any available structure. They also require that the particles remain
coherent, without interacting with the surrounding matter, between production and recombination, over distances much longer than
the decay lengths of the $Z$ boson and of the top quark, which decay at the production point. Neither condition can be met at a
collider.
The pseudo-spin discretization of Sec.~\ref{sec:pseudospin} requires instead the orbital parity $\Pi$, which acts as
$\sigma_x$ on the pseudo-spin qubits. Parity-type observables of this kind can be measured for continuous variables of light, the
quadratures of the field, through displacements and photon counting~\cite{Banaszek:1998wcc}, and pseudo-spin Bell tests based on them
have been proposed~\cite{Chen:2002elr,Gour:2003wsm}. Unlike the two-path interference above, these are proposals for light, and no
analogous measurement exists for the particles produced at a collider.

The joint construction nevertheless adds something that can be measured. For the momentum state alone, the only measurable content
is $p_h=\frac12$, which carries no quantum information. The spin states $\rho^{(h)}_s$, instead, can be reconstructed by spin
tomography restricted to the events in each hemisphere configuration, a variant of the measurements of top-quark spin entanglement
by ATLAS and CMS~\cite{ATLAS:2023fsd,CMS:2024pts} and of the analyses proposed for $H\to ZZ^*$~\cite{Aguilar-Saavedra:2022wam}.
What they test is the entanglement of the spins, not that of the momenta.

Although the momentum coherence cannot be measured, it can be inferred, within quantum mechanics, from
angular-momentum conservation. A classical mixture of directions, $\rho_p=\int d\Omega\,f(\Omega)\ket{\vec p,-\vec p}\!\bra{\vec p,-\vec p}$,
has a weight proportional to $2L+1$ in the partial wave $L$, whatever its angular distribution $f$, and contains even
and odd $L$ in equal measure. A state of definite total angular momentum restricts $L$ to one or a few values, and a state of definite parity to its even or to its odd values. Such a state is therefore necessarily a coherent superposition of directions. In the canonical basis, \eq{eq:partial_waves} turns
this restriction into a statement on the coarse-grained state. In $H\to ZZ^*$ only even waves are allowed, the state is
$\ket{\Psi^+}_p$, and its weight is the fraction of the $S$ wave, which the spin state of the two $Z$ bosons, reconstructed in the
canonical basis, determines through the singlet fraction. This is the two-particle counterpart of the spherical wave in Mott's
analysis of $\alpha$-ray tracks~\cite{Mott1929,Figari2014}. There the $\alpha$ particle emitted in an $S$ wave by a nucleus,
treated as infinitely heavy, is a superposition of all directions, and each track nevertheless shows a single straight direction,
selected by the interaction with the detector. When the recoil of the emitter is restored, as for two particles of comparable mass,
the spherical wave describes the relative momentum, and the superposition of directions becomes a superposition of back-to-back
pairs: fixing the angular momentum puts the momenta of the two particles in an entangled state, and the detection of one direction
fixes the other. The same argument would give $\kappa_p=1$ for $q\bar q\to t\bar t$, whose $1^{--}$ pairs at leading order have
$S=1$ and $L=0,2$, both even, but at the LHC this channel cannot be isolated from $gg\to t\bar t$, whose odd waves spoil it. In
$pp\to t\bar t$ the total angular momentum is therefore not definite, and near threshold the spin-singlet fraction gives only a lower
bound on the momentum coherence. For jets, whose partons are massless and
whose spins are not measured, neither the canonical basis nor the spin state is available, and no inference is possible. This is
neither a measurement of the coherence nor a witness in the technical sense, since no observable sensitive to it is measured: the
inputs, the quantum numbers of the source and the spin state, are measured, and the coherence follows from them within quantum
mechanics. The situation differs from that of the spins: once the decays are trusted as polarimeters, the off-diagonal elements of
the spin state are measured, since the decay distributions are sensitive to all the elements of the state. For the momenta, instead, no
measured quantity is sensitive to the off-diagonal elements, which are deduced from the source through the conservation law.

Even for $\rho_{\rm meas}$, the integration of the local spin states over a hemisphere requires identifying the spin frames at
different directions. The average in a fixed basis, such as the canonical basis along the beam, gives a genuine mixed state. The
average in the helicity basis, which is the one of the experimental analyses, gives a ``fictitious''
state~\cite{Afik:2022kwm,Cheng:2023qmz,Cheng:2024btk}, whose entanglement witnesses the presence of an entangled state in the
ensemble without being the density matrix of that ensemble. The dependence on the basis found for the coarse-grained states is
therefore also present, in a milder and well-understood form, in the measurable ones. It does not, however, affect the conclusions drawn from the measurements. Both the hemisphere-conditioned spin states and their helicity average are obtained from the joint state of \eq{eq:joint_def} by local operations and classical communication: the momentum of each top quark is measured and its spin is referred to the frame of its own momentum. Since these operations cannot create entanglement, the spin entanglement found in either is a lower bound on the entanglement between the $t$ and the $\bar t$ in the joint state, irrespective of the entanglement between momenta and spins. The coarse-grained momentum and joint states
computed here, including $\mathcal C_p$, $\mathcal N(p|s)$ and $\mathcal C_s$, are predictions of the $S$-matrix formalism. The
hemisphere-conditioned spin states of \eq{eq:rho_meas} are the part of the structure that can be reconstructed from data. For final states with jets, which carry no measurable spin, even the hemisphere-conditioned spin states of \eq{eq:rho_meas} are
not available, and nothing of the structure computed in Sec.~\ref{sec:jets} can be reconstructed from data.

The fact that this entanglement cannot be measured, and can at most be inferred, does not make it irrelevant. In the analyses of spin entanglement at
colliders, as in the event generators used to simulate them, the momenta of the final particles are treated as classical
quantities: each event has definite momenta, and the quantum state is attributed to the spins alone, with the momenta acting as
labels. The coarse-grained states computed here show that this picture is incomplete. The $S$ matrix produces a coherent
superposition over the directions of the pair, and, within the coarse graining and the choice of spin basis, the momenta are entangled with each other and, in $q\bar q\to t\bar t$, with the spins. The classical
behavior of the momenta follows from the observables available at a collider, which are all diagonal in the momenta and therefore
blind to this coherence, and from the interaction with the detector, which destroys it, as in Mott's analysis recalled above, not from its absence in the state
produced by the collision. The spin entanglement measured at colliders is thus a
property of a larger state, in which the momenta are themselves quantum degrees of freedom.

\section{Summary and discussion}
\label{sec:summary}

In this paper we have studied the entanglement of the momenta of particle pairs produced at the LHC. By means of hemispherical projections,
we have discretized the infinite-dimensional momentum state of the pair into a state of two
qubits, spanned by the configurations $\ket{\f;\bk}$ and $\ket{\bk;\f}$. We have computed this coarse-grained state at leading
order for three processes, the decay $H\to ZZ^*$, top-quark pair production and the production of final states with jets, and we
have characterized it with the concurrence $\mathcal C$, which measures the entanglement, and with the Horodecki parameter
$\mathfrak m_{12}$, which determines the maximal violation of the CHSH inequality. Keeping the spins, we have also computed the
joint state of momenta and spins.

All the results follow from the dependence of the helicity amplitudes on the azimuthal angle $\phi$
around the beam, which is a phase $e^{i\nu\phi}$. For hemispheres transverse to the beam, every amplitude with an odd $\nu$
contributes the Bell state $\ket{\Psi^-}$, every amplitude with $\nu=0$ contributes $\ket{\Psi^+}$, and the amplitudes with an even
$\nu\neq0$ do not contribute. For hemispheres along the beam only $\nu=0$ contributes. The coarse-grained state of each process is
therefore determined by which azimuthal modes its amplitudes contain, and it is a Bell state whenever the surviving modes are all
odd or all equal to zero. Summarizing our results:

\begin{itemize}
\item \textbf{Higgs boson decay.} The decay $H\to ZZ^*$ gives the Bell state $\ket{\Psi^+}$ for any choice of hemispheres, any
invariant masses of the two $Z$ bosons and any production mechanism of the Higgs boson, since a scalar carries no memory of how it
was produced. In the helicity basis the projection keeps only the longitudinal $Z$ bosons, whose amplitude is isotropic. They
account for a fraction $0.69$ of the decays after the average over the masses, and their helicities are not entangled. In the
canonical basis, with the spins quantized along the beam, the same momentum state comes with the spin singlet of the two $Z$
bosons, which is maximally entangled.
\item \textbf{Top-quark pairs.} The two partonic channels behave differently. For hemispheres transverse to the beam, $gg\to t\bar t$
gives $\ket{\Psi^-}$ at all energies, because its amplitudes contain only odd modes or even modes that drop out. In
$q\bar q\to t\bar t$ the helicity-conserving amplitudes give $\ket{\Psi^-}$ and the helicity-flip amplitudes give $\ket{\Psi^+}$,
with a relative weight of order $m_t^2/\shat$, so that the state is a mixture that becomes the Bell state $\ket{\Psi^-}$ at high
energy. Combined with the PDF4LHC21 luminosities at $14$~TeV, the two channels give an inclusive state with $\mathcal C=0.88$ and
$\mathfrak m_{12}=1.78$. The concurrence grows with the invariant mass of the pair, from $0.85$ in the first bin of $m_{t\bar t}$ ($0.82$ at threshold) to $0.98$ above
$2.5$~TeV, as the helicity-flip contribution decreases. For hemispheres along the beam only $q\bar q\to t\bar t$ contributes, and
the state is $\ket{\Psi^+}$. The pseudo-spin operators, which keep the whole state rather than its projection onto the hemisphere
states, give a much smaller inclusive concurrence, $0.32$, concentrated near threshold: the two discretizations probe different
properties of the same state.
\item \textbf{Momenta and spins.} When the spins are kept, momenta and spins become entangled with each other only in
$q\bar q\to t\bar t$, through the coherence between the helicity-conserving and the helicity-flip amplitudes. In $pp$ collisions
this entanglement is small: near threshold the $gg$ channel, whose state is a product of momentum and spin, dominates, and at high
masses, where $q\bar q\to t\bar t$ dominates, the helicity-flip amplitudes that generate it are suppressed by $\sqrt{1-\beta^2}$. In the canonical basis
the hemisphere integrals separate the partial waves: their sum selects the $S$ wave and their difference the waves with odd orbital
angular momentum. Parity and angular momentum then fix the momentum state: the $1^{--}$ pairs of $q\bar q\to t\bar t$ and the
$0^{++}$ pairs of the Higgs boson decay give $\ket{\Psi^+}$, while the odd waves of $gg\to t\bar t$ reduce the coherence, and, with the hemisphere states,
momenta and spins are never entangled.
\item \textbf{Final states with jets.} For jets the two objects must be distinguishable, as for $b\bar b$ with charge tagging, for
$\gamma+$jet and for a quark jet with a gluon jet. Since the partons are massless, their amplitudes contain only modes with
$\nu\neq0$, and the result is the same in all the channels that contribute: $\ket{\Psi^-}$ for hemispheres transverse to the beam, for any acceptance and
any parton distributions, and a vanishing projection for hemispheres along the beam. The parton distributions only fix the fraction
of the state that the projection keeps, which is small for $b\bar b$, about $0.02$, because the dominant channel $gg\to b\bar b$
does not contribute, and about $0.2$ for $\gamma+$jet and for a quark jet with a gluon jet.
\end{itemize}

 The trace over the spins that defines the momentum state requires identifying the spin
states of a particle at different momenta, and the coarse-grained state depends on this choice. In the canonical basis the inclusive
concurrence of $t\bar t$ pairs is $0.61$, rather than $0.88$. For massless partons no canonical basis exists, and the helicity states
cannot be given phases that are continuous over all directions. A different, equally standard phase convention turns the Bell
states of the jet final states into mixed states with concurrences between $0.46$ and $0.73$ for hemispheres transverse to the
beam, and gives non-vanishing states for hemispheres along the beam. The entanglement of the
coarse-grained momenta is therefore not a property of the momenta alone, but of the momenta together with the chosen decomposition
of each particle into momentum and spin.

 All the observables available at a collider are diagonal in the momenta. None of the entanglement
that involves the momenta, between the two momenta or between momenta and spins, can therefore be witnessed with collider data
(Sec.~\ref{sec:measurable}). What can be reconstructed are the spin states of the events in each hemisphere configuration, which
test the entanglement of the spins. The momentum coherence, though not measurable, can be inferred within quantum
mechanics from angular-momentum conservation, since a classical mixture of directions contains all partial waves. In the canonical basis this inference is possible
for $H\to ZZ^*$, only as a bound for $t\bar t$, and not for jets. Even if it cannot be measured, this entanglement shows that the momenta, usually treated as classical labels of the events, are
quantum degrees of freedom of the final state (Sec.~\ref{sec:measurable}).

 Our results hold at leading order. Beyond it the virtual corrections modify the helicity amplitudes, and the
emission of additional partons, once traced over, makes the state of the pair mixed and can reduce its entanglement. The same
construction applies to any two-body final state, such as the production of pairs of gauge bosons or the Drell--Yan process, and a
finer partition of the directions, with more than two cells for each particle, would resolve more of the angular structure of the
amplitudes.

\begin{acknowledgments}
LM is supported by the Estonian Research Council under the RVTT3, TK202 and  PRG1884 grants.
\end{acknowledgments}

\bibliographystyle{JHEP}
\bibliography{bell}

\end{document}